\documentclass[prl,aps,twocolumn,groupedaddress,floats,final,nopacks,superscriptaddress]{revtex4-2}
\usepackage{graphicx}
\usepackage{subfigure}
\usepackage{amssymb}
\usepackage{latexsym}
\usepackage{epsfig}
\usepackage{psfrag}
\usepackage{dcolumn}
\usepackage{amsmath,amsfonts,amssymb,bm,ulem}
\usepackage{color}
\usepackage{float}
\usepackage[dvipsnames]{xcolor}
\usepackage[colorlinks=true, linkcolor=blue, citecolor=blue, urlcolor=blue]{hyperref}

\newcommand{\be}{\begin{equation}}
\newcommand{\ee}{\end{equation}}
\newcommand{\bea}{\begin{eqnarray}}
\newcommand{\eea}{\end{eqnarray}}

\begin{document}
\title{Symmetry-Respecting Hamiltonian of Kelvin Waves: The Ultraviolet Origin of a Long-Standing Infrared Paradox
}

\author{Evgeny Kozik}
\affiliation{Physics Department, King's College London, Strand, London WC2R 2LS, UK}

\author{Boris V. Svistunov}
\affiliation{Department of Physics, University of Massachusetts, Amherst, MA 01003, USA}


\begin{abstract}
The Kelvin-wave cascade has long been mired in controversy: Geometric symmetries dictate local energy transfer in wave-number space and a $17/5$ spectrum, whereas an explicit derivation predicts nonlocal transfer and an $11/3$ spectrum. The two spectra are so close that they are difficult to distinguish reliably in direct simulations and even in a recent experiment. We trace the paradox to the standard ultraviolet regularization, which gives rise to a spurious torque in the Kelvin-wave model. Symmetry-respecting regularization of the Hamiltonian restores locality and resolves the controversy. The flaw, not in a derivation but in a premise accepted by both sides, was exposed by artificial intelligence, illustrating its potential for critical reasoning.
\end{abstract}

\maketitle

At temperatures close to absolute zero, a superfluid has no viscosity to dissipate turbulent motion~\cite{Vinen2006,KozikSvistunov2009,Vinen2010,SvistunovBabaevProkofev2015,Skrbek2021,Barenghi2023types,Barenghi2023book}. Energy that reaches the scale of the distance between quantized vortex lines is instead transferred to shorter wavelengths by Kelvin waves, helical distortions of the lines~\cite{Svistunov1995,Vinen2003,KozikSvistunov2004,KozikSvistunov2009}, until it is radiated away as sound~\cite{Vinen2001,KozikSvistunov2005phonon}. This Kelvin-wave cascade is a central element of the theory of superfluid turbulence in the zero-temperature limit~\cite{KozikSvistunov2009} and a rare example of wave turbulence on a one-dimensional object. In superfluid helium, individual Kelvin waves have been visualized~\cite{Fonda2014,Minowa2025}, and possible signatures of Kelvin-wave turbulence have very recently been observed in a rotating vortex lattice, although their interpretation remains open~\cite{Lorin2026}. Superfluid turbulence is also the final stage of Bose--Einstein condensation far from equilibrium~\cite{Svistunov1991,BerloffSvistunov2002}. This picture is now supported by experiments tracking the growth of coherence~\cite{Martirosyan2025} and the decay of the vortex tangle~\cite{Morris2026} in an ultracold atomic gas, with the Kelvin-wave cascade potentially becoming observable in the future, provided the vortex core is sufficiently small.

Somewhat ironically, the first direct observation and characterization of the Kelvin-wave cascade was reported recently not in a superfluid but in a classical liquid, along the core of a single vortex in water~\cite{Barckicke2026}. This is reminiscent of how Kelvin predicted these waves in 1880~\cite{Kelvin1880}, long before superfluidity was discovered.

Despite this remarkable experimental progress, the theory of the cascade remains unsettled. Its kinetic theory, with a definite prediction for the energy spectrum, was derived by us (KS) in 2004~\cite{KozikSvistunov2004}, building on the earlier scenario of Ref.~\cite{Svistunov1995}. For weak waves, the leading process that transfers energy was found to be the elastic scattering of three Kelvin waves, or kelvons in quasiparticle language, into three, because the scattering of two into two is trivial in one dimension. The water experiment has now confirmed this: it detected six-wave resonances and no nontrivial four-wave ones~\cite{Barckicke2026}. Yet how the six-wave processes sustain the cascade, and hence its very mechanism, has been in dispute for more than fifteen years. 

If the energy transfer is local in the space of the wave number $k$, so that all six waves have comparable lengths, dimensional analysis of the kinetic equation fixes the KS spectrum, $n_k\propto k^{-17/5}$ for the kelvon occupation numbers, or $E_k\propto k^{-7/5}$ for the energy~\cite{KozikSvistunov2004}. Laurie \textit{et al.}~\cite{Laurie2010} challenged this premise. Their explicit calculation gave an effective six-wave amplitude that is linear in the wave number $q$ of a long wave as $q\to 0$. The KS
collision integral then diverges at long wavelengths. L'vov and Nazarenko (LN)~\cite{LvovNazarenko2010} concluded that a qualitatively different process drives the cascade: two of the six waves are much longer than the rest, and the other four in effect scatter off one another on a line bent by the large-scale motion. This mechanism gives $n_k\propto k^{-11/3}$, or $E_k\propto k^{-5/3}$, with a prefactor set by the mean-square tilt of the line at large scales~\cite{Boue2011}. 

The objection to this result is one of symmetry~\cite{KozikSvistunov2010symmetry}. A very long wave is locally nothing but a tilt of the line, and tilting a straight vortex line cannot have any dynamical consequences because of the rotational symmetry of the system. Short waves should therefore respond only to the curvature of the long wave, and the linear term must cancel~\cite{KozikSvistunov2010symmetry,KozikSvistunov2010comment,Sonin2012}. The reply~\cite{Lebedev2010reply} was that rotational invariance does not forbid kelvon scattering vertices linear in $q$~\cite{LebedevLvov2010} because the normal modes are measured from a fixed axis, so only direct calculation could decide. Extensive later exchanges did not resolve the matter~\cite{LvovNazarenko2012comment,Sonin2012reply,EltsovLvov2020,Sonin2020comment,EltsovLvov2020reply}. 

Simulations have not settled the question either. They have largely relied on spectral comparisons, which test the underlying mechanism only indirectly. The two predicted exponents, $17/5$ and $11/3$, differ by
less than $10\%$, while a typical inertial range spans only about a decade. Different
studies have accordingly favored
KS~\cite{KozikSvistunov2005,KozikSvistunov2010spectrum,Boffetta2009} or
LN~\cite{Boue2011,Krstulovic2012,BaggaleyLaurie2014,Kondaurova2014,Villois2016,MullerKrstulovic2020}, while others have remained inconclusive~\cite{BaggaleyBarenghi2011,Proment2013,ClarkDiLeoni2015}. Even the recent water experiment~\cite{Barckicke2026}, despite its unprecedented resolution of the spectrum over a decade in wave number, could not definitively distinguish between the conflicting predictions. Thus, after two decades of intensive investigation, a fundamental question remains unresolved: the physical picture dictated by symmetry appears to be at odds with the explicit mathematics.

In this Letter, we show that, counterintuitively, the $q$-linear term and the corresponding dependence of the kinetics on the long-wavelength tilt are artifacts of the \textit{ultraviolet} regularization employed in Kelvin-wave theory. A seemingly natural regularization---whereby pairs of points in the Kelvin-wave Hamiltonian~\cite{Svistunov1995} are excluded if their separation \textit{along the parametrization axis} is smaller than the vortex core radius---was implicit in our derivation of the kelvon Hamiltonian~\cite{KozikSvistunov2004}, elaborated in Ref.~\cite{KozikSvistunov2009}, and adopted by both sides of the nearly two-decade-long debate as the standard Hamiltonian model (SHM) of Kelvin waves. The SHM was employed in Ref.~\cite{Laurie2010} in a tour de force explicit calculation to demonstrate the nonlocality of the Kelvin-wave cascade. The symmetry argument~\cite{KozikSvistunov2010symmetry}, invoked to invalidate the result of Ref.~\cite{Laurie2010}, was, in contrast, formulated in terms of the \textit{arc length}, which implies a regularization imposed along it. Although the axial and arc-length parametrizations intuitively appear equivalent in the small-kelvon-amplitude limit in which the SHM is applied, the former gives rise to a spurious slope-dependent term that is not invariant under rotations and does not vanish in the limit of an infinitesimal vortex core. That the Hamiltonian behind the LN scenario violates tilt symmetry in the essential sixth-order terms had indeed been pointed out~\cite{Sonin2012,Sonin2012reply}, but this was attributed to an improper truncation of the expansion in powers of the amplitude. Although both sides adopted the SHM, the symmetry argument and the explicit calculation in effect referred to different models with different cascade mechanisms, and the SHM with the axial cutoff, which we ourselves introduced, is inadequate for a physical description of the Kelvin-wave cascade.

Here we reformulate the SHM of Kelvin waves using a cutoff based instead on the real-space distance between points, rendering the Hamiltonian exactly rotationally invariant. Rotational symmetry then yields an identity for the six-wave amplitude, expressed directly in terms of the normal modes of the kinetic equation, implying that the $q$-linear term vanishes. With this term gone, long-wavelength modes lose their dominant role: the KS collision integral converges (and vanishes) for the $17/5$ spectrum. For a broad class of spectra, the collision integral remains insensitive to modifications of the spectrum at much longer wavelengths, which is the physical content of its locality.

This result casts the existing simulations in a curious light. What matters is whether the model respects the tilt symmetry, a concern raised for the geometry of the simulations~\cite{Sonin2020comment} but more critical for the treatment of the vortex core. In our own simulations~\cite{KozikSvistunov2005,KozikSvistunov2010spectrum}, the lattice Hamiltonian excluded neighboring points by their separation along a fixed axis. This breaks the symmetry and, as we now understand, should have produced the LN spectrum, yet the results were perfectly consistent with the $17/5$ law. Conversely, although the Gross--Pitaevskii equation is exactly tilt invariant and must yield the $17/5$ law for sufficiently long-wavelength weak waves, its simulations were interpreted as favoring LN~\cite{Krstulovic2012,Villois2016,MullerKrstulovic2020}, even though they probed wavelengths comparable to the vortex core, where neither prediction is expected to hold. Even two local models that both contain the $q$-linear vertex by construction were reported to follow different spectra~\cite{Boffetta2009,Boue2011}. A fitted exponent alone thus does not identify the mechanism. The tilt-invariant interaction is weak, so even a slight violation of the symmetry by the numerical scheme can dominate the energy transfer. A decisive test should therefore verify the tilt symmetry first, and then probe the mechanism itself by measuring the energy transferred by collisions that involve very long waves, which LN requires to dominate and KS requires to be negligible.

\textit{How artificial intelligence (AI) challenged an established premise.}---Confident in both the tilt-symmetry argument~\cite{KozikSvistunov2010symmetry} and the validity of the original SHM~\cite{KozikSvistunov2004, KozikSvistunov2009}, we prompted ChatGPT to examine the problem, expecting it to identify an error in the collision-integral calculation of Ref.~\cite{Laurie2010}. To our surprise, ChatGPT traced the contradiction not to the calculation but to the tilt-symmetry-breaking ultraviolet regularization of the SHM. It then proposed a resolution in terms of spatially local counterterms emerging naturally from the arc-length-cutoff regularization and restoring tilt symmetry. We, in turn, proposed the soft-core regularization [Eq.~(\ref{eq:Ha})] and prompted ChatGPT to relate the two approaches. We then asked Claude to verify the findings, and both models to demonstrate explicitly that the properly regularized SHM conserves the transverse component of angular momentum, whereas the original SHM does not. Below we present the resulting theory, with algebraic details provided in the Supplemental Material~\cite{SM}. This work illustrates the potential of artificial intelligence (AI) for critical scientific reasoning: rather than identifying an error in a calculation that appeared to violate physical principles, it exposed a flaw in a premise accepted by both sides of the debate, demonstrating the ability of AI to question established scientific knowledge rather than merely reproduce or extend it.

\textit{Noncommuting limits.}---Consider the vortex-line Hamiltonian that generates the Biot--Savart equation of vortex-line motion~\cite{Svistunov1995} regularized by the vortex core size $a$, the length scale at which treating the vortex as an infinitely thin line breaks down:
\begin{equation}
H_a=\int\! dz_1dz_2
\frac{1+\operatorname{Re}(w_1'^*w_2')}
{\sqrt{(z_1-z_2)^2+|w_1-w_2|^2+a^2}}.
\label{eq:Ha}
\end{equation}
Here $w_j=w(z_j)=x(z_j)+iy(z_j)$ is the complex canonical field, which combines the $x$ and $y$ coordinates of the vortex line parametrized by the Cartesian coordinate $z$, and $w_j'=dw(z_j)/dz_j$. The Hamiltonian here and throughout is written in units of $\kappa/(4\pi)$, where $\kappa$ is the fluid-specific circulation quantum, and time is correspondingly measured in units of $4\pi/\kappa$, so that the equation of motion is $i\dot{w}=\delta H/\delta w^*$~\cite{Svistunov1995}. The Hamiltonian (\ref{eq:Ha}) is explicitly rotationally invariant because it is, in fact, a double line integral over the vortex line, which depends only on scalar products and distances. We compare this soft-core cutoff with two sharp ones, $\mathcal{C}_{\mathrm{arc}}, \mathcal{C}_{\mathrm{orig}}$: 
\begin{equation}
H^{\mathrm{arc}, \mathrm{orig}}_a=\int_{\mathcal{C}_{\mathrm{arc}, \mathrm{orig}}}\! dz_1dz_2
\frac{1+\operatorname{Re}(w_1'^*w_2')}
{\sqrt{(z_1-z_2)^2+|w_1-w_2|^2}}.
\label{eq:Harc-orig}
\end{equation}
The first is geometric, $\mathcal{C}_{\mathrm{arc}}=\{|\xi(z_1)-\xi(z_2)|>a\}$: it keeps only pairs whose separation along the vortex line exceeds $a$, where $\xi(z)$ is the arc length and $d\xi/dz=\sqrt{1+|w'|^2}$. The second is the axial cutoff of the original SHM~\cite{KozikSvistunov2004,KozikSvistunov2009}, $\mathcal{C}_{\mathrm{orig}}=\{|z_2-z_1|>a\}$. The key observation is that the regularizations in $H_a$ and $H^{\mathrm{arc}}_a$ do not depend on the choice of the $z$ axis, whereas the axial cutoff in $H^{\mathrm{orig}}_a$ does. 

In the $a\to 0$ limit---e.g., in $^4$He, the vortex core size is orders of magnitude smaller than all other relevant length scales~\cite{Vinen2006}---the three Hamiltonians differ only in the contribution from short distances $s=z_2-z_1$, $|s|<\ell$ with $a\ll\ell\ll k_{\max}^{-1}$, where $k_{\max}$ is the largest wave number of interest. To leading order at small $s$, the corresponding contribution to the integral over $z_2$ is
\begin{align}
I_a(u)
&=\int_{-\ell}^{\ell}
\frac{1+u}{\sqrt{(1+u)s^2+a^2}}\,ds \nonumber\\
&=2\sqrt{1+u}\,\ln\frac{2\ell}{a}
+\sqrt{1+u}\,\ln(1+u)+\mathcal{O}(a^2/\ell^2),
\label{eq:Ia}
\end{align}
with the shorthand notation $u=|w'(z_1)|^2$. The arc-length cutoff becomes $\mathcal{C}_{\mathrm{arc}}=\{|s|>a/\sqrt{1+u}\}$, so that the corresponding contributions to $H^{\mathrm{arc}, \mathrm{orig}}_a$ are, respectively,
\begin{align}
I_a^{\mathrm{arc}}(u)
&=2\sqrt{1+u}\,\ln\frac{\ell}{a}
+\sqrt{1+u}\,\ln(1+u),
\label{eq:Iarc}\\
I_a^{\mathrm{orig}}(u)
&=2\sqrt{1+u}\,\ln\frac{\ell}{a}.
\label{eq:Iorig}
\end{align}

The difference between $H_a$ and $H^{\mathrm{arc}}_a$, $2\ln2 \int \sqrt{1+|w'|^2} dz$, is thus proportional to the length of the vortex line and is removed entirely by rescaling the core size~\cite{SM}:
\be
H_a=H_{a/2}^{\mathrm{arc}}+\mathcal{O}\bigl[(ak_{\max})^2\bigr] .
\ee
(We omit logarithmic factors in the estimates of corrections.) The freedom in choosing the value of $a$ is intrinsic to the Biot--Savart framework, where $a$ should be understood as a single parameter that accounts for the effects of the unresolved length scales $\sim a$, whose contributions are intrinsically proportional to the vortex-line length~\cite{KozikSvistunov2009}. Its value is chosen to match characteristic dynamical timescales, e.g., through the observed kelvon dispersion. 

The term $\sqrt{1+u}\,\ln(1+u)$, in contrast, cannot be absorbed into the line length by any choice of $a$. It survives the $a\to0$ limit and is entirely absent from the original SHM, which is thus seen to miss a finite contribution:
\begin{align}
&H^{\mathrm{arc}}_a-H^{\mathrm{orig}}_a
=\int dz\,\sqrt{1+|w'|^2}\,\ln\!\left(1+|w'|^2\right) \nonumber\\
&\quad=\int\! dz
\left[|w'|^2-\frac{1}{24}|w'|^6+\mathcal{O}(|w'|^8)\right],\;\; a\to0.
\label{eq:DeltaH}
\end{align}
The expansion has no $|w'|^4$ term, so the four-wave interaction is unchanged, but both the dispersion and the bare six-wave interaction acquire finite corrections.

\textit{Broken and restored tilt symmetry.}---Remarkably, the missing contribution~(\ref{eq:DeltaH}) can also be derived from symmetry alone, without comparing different regularizations. Invariance under rotations about axes perpendicular to $z$, corresponding to tilts of the vortex line, implies conservation of its transverse angular momentum~\cite{KozikSvistunov2010symmetry,SvistunovBabaevProkofev2015},
\begin{equation}
L_\perp=\int dz\left[2zw-|w|^2w'\right].
\label{eq:Lperp}
\end{equation}
As with $H_a$, the integral defining $H_a^{\mathrm{arc}}$ is manifestly rotationally invariant because its cutoff is defined in terms of arc length. However, since its integration limits, $\mathcal{C}_\mathrm{arc}$, explicitly depend on the canonical variable $w$, the invariance of $H_a^{\mathrm{arc}}$ as a Hamiltonian requires more care (see below). 

The violation of tilt symmetry by $H_a^{\mathrm{orig}}$ is intuitively clear: tilting the line preserves the energy contribution of each pair of points but changes their separation along the axis, causing some pairs to cross the cutoff $|z_2-z_1|=a$. These boundary terms alone give rise to a nonzero Poisson bracket $\dot L_\perp=\{L_\perp,H_a^{\mathrm{orig}}\}$~\cite{SM}:
\begin{align}
\dot L_\perp&=2i\int dz\,[w(z+a)-w(z)]\,K(z,z+a)\nonumber\\
&\to2i\int dz\,w'\sqrt{1+|w'|^2}\qquad(a\to0)\nonumber\\
&=i\int dz\,|w'|^2w'+\mathcal{O}(|w'|^5),
\label{eq:torque}
\end{align}
where $K(z_1,z_2)$ is the integrand of $H_a^{\mathrm{orig}}$, Eq.~(\ref{eq:Harc-orig}). This torque is entirely spurious: with the axial cutoff $\mathcal{C}_\mathrm{orig}$, the energy of a vortex line depends on its tilt relative to the arbitrary $z$ axis, no matter how thin the core is. In contrast, with the arc-length cutoff $\mathcal{C}_\mathrm{arc}$, the Poisson bracket $\{L_\perp,H_a^{\mathrm{arc}}\}$ vanishes because the integration limits move together with the points on the line when it is tilted~\cite{SM}.

Conversely, symmetry dictates how $H_a^{\mathrm{orig}}$ must be corrected. A local term $\int f(u)\,dz$ with $u=|w'|^2$ compensates the torque at $a\to0$ for every shape of the line only if $2(1+u)\,df/du-f=2\sqrt{1+u}+\mathrm{const}$~\cite{SM}, which gives $f=\sqrt{1+u}\,\ln(1+u)+c_1\sqrt{1+u}+c_0$. The constant $c_0$ does not affect the dynamics, and $c_1$ multiplies the length of the line and is therefore absorbed into the choice of $a$. Among local functions of the slope, the correction is thus unique, and it is precisely the contribution~(\ref{eq:DeltaH}) that the original SHM misses.

\textit{Rotationally invariant Hamiltonian of Kelvin waves.}---In view of its equivalence to $H_a^{\mathrm{arc}}$, we adopt $H_a$ (\ref{eq:Ha}) as the SHM. The explicit kelvon Hamiltonian is then formulated as an expansion of Eq.~(\ref{eq:Ha}) in the small parameter $\alpha(z_1,z_2)=|w(z_1)-w(z_2)|/\sqrt{(z_1-z_2)^2+a^2} \ll 1$, which implies that the amplitudes of the Kelvin waves are small relative to their wavelengths. Self-reconnections of the vortex lines limit $\alpha$ to order one and, in the regime $\alpha\sim1$, sustain the decay with the spectrum $n_k \propto k^{-3}$ up to logarithmic corrections~\cite{Svistunov1995, KozikSvistunov2009}. However, at sufficiently large $k$, kelvon scattering can carry the energy flux at smaller amplitudes, so that reconnections cease and the cascade enters the weakly turbulent regime with $\alpha \ll 1$ across the majority of its inertial range, where $\alpha$ gets progressively smaller due to the steeper $n_k \propto k^{-17/5}$ spectrum~\cite{KozikSvistunov2004}. The Kelvin-wave theory is thus intrinsically in the regime of small relative amplitudes, making the expansion of the Hamiltonian in powers of the slope $w'$ well controlled, $H_a=H_0+H_1+H_2+\mathcal{O}(|w'|^8)$ with
\begin{align}
H_0&=\frac12\!\int\!\frac{dz_1dz_2}{\sqrt{(z_1-z_2)^2 + a^2}}\left[2\operatorname{Re}(w_1'^*w_2')-\alpha^2\right],\nonumber\\
H_1&=\frac18\!\int\!\frac{dz_1dz_2}{\sqrt{(z_1-z_2)^2 + a^2}}\left[3\alpha^4-4\alpha^2\operatorname{Re}(w_1'^*w_2')\right],\label{eq:Hinv}\\
H_2&=\frac1{16}\!\int\!\frac{dz_1dz_2}{\sqrt{(z_1-z_2)^2 + a^2}}\left[6\alpha^4\operatorname{Re}(w_1'^*w_2')-5\alpha^6\right],\nonumber
\end{align}
where the double integrals are taken over the whole $z$ axis and the constant energy of a straight line is omitted.

Note that our definition of the small parameter $\alpha$ differs from the previous one, $\alpha=|w_1-w_2|/|z_1-z_2|$, which was used together with the axial cutoff $\mathcal{C}_{\mathrm{orig}}$~\cite{KozikSvistunov2004,KozikSvistunov2009}. The new definition incorporates the symmetry-respecting regularization of $H_a$: although $\alpha$ itself changes under a tilt with either definition, the denominator of Eq.~(\ref{eq:Ha}) is now exactly $\sqrt{(z_1-z_2)^2+a^2}\,\sqrt{1+\alpha^2}$, which depends only on the real-space distance between the points, and the integration is unconstrained.

In the expanded form, the rotational symmetry holds order by order. A tilt mixes different powers of the slope, so that $H_0$, $H_1$, and $H_2$ are not invariant separately, but their changes under a tilt cancel between neighboring orders~\cite{SM}.

\textit{Bare kelvon vertices.}---For a line of unit length, we expand $w(z)=\sum_k w_k e^{ikz}$, so that $i\dot{w}_k=\partial H/\partial w_k^*$ and
\begin{align}
H_0&=\sum_k\omega_k|w_k|^2,\;\;\;
H_1=\frac14\!\sum_{1+2=3+4}\!\!A_{12}^{34}w_{k_1}w_{k_2}w_{k_3}^*w_{k_4}^*,\nonumber\\
H_2&=\frac1{36}\!\sum_{1+2+3=4+5+6}\!\!B_{123}^{456}w_{k_1}w_{k_2}w_{k_3}w_{k_4}^*w_{k_5}^*w_{k_6}^*,
\label{eq:modes}
\end{align}
where the sums and the vertices use the shorthand $1\equiv k_1$, $2\equiv k_2$, etc. For $ka\ll1$, the kelvon dispersion is
\begin{equation}
\omega_k=k^2\left[\ln\frac2{ka}-\gamma-\frac12\right],
\label{eq:dispersion}
\end{equation}
where $\gamma=0.577\ldots$ is Euler's constant. With the notation $\rho=\sqrt{x^2+a^2}$, $s_j=2\sin(k_jx/2)$, and $c_{ir}=\cos[(k_i+k_r)x/2]$, the bare vertices take the compact form
\begin{align}
A_{12}^{34}&=\int_0^\infty\!\frac{dx}{\rho^3}\biggl[\frac{3}{\rho^2}\prod_{j=1}^4s_j
-\!\sum_{\substack{i=1,2\\r=3,4}}\!k_ik_rc_{ir}\!\prod_{j\ne i,r}\!s_j\biggr],\label{eq:A}\\
B_{123}^{456}&=3\!\int_0^\infty\!\frac{dx}{\rho^5}\biggl[\sum_{\substack{i=1,2,3\\r=4,5,6}}\!k_ik_rc_{ir}\!\prod_{j\ne i,r}\!s_j
-\frac{15}{2\rho^2}\prod_{j=1}^6s_j\biggr].
\label{eq:B}
\end{align}
In the original SHM, $\rho$ is replaced by $x$, and the integrals start from the cutoff. This affects the dispersion $\omega_k^{\mathrm{orig}}$ and the vertices $A^{\mathrm{orig}}$ and $B^{\mathrm{orig}}$~\footnote{Our vertices are normalized differently from those of Ref.~\cite{KozikSvistunov2009}: $A^{\mathrm{orig}}=8\pi A_{\mathrm{KS}}$ and $B^{\mathrm{orig}}=36\pi B_{\mathrm{KS}}$, where $A_{\mathrm{KS}}$ and $B_{\mathrm{KS}}$ are given by Eqs.~(46) and~(47) there and $B_{\mathrm{KS}}$ is symmetrized over its incoming and over its outgoing indices~\cite{SM}.} differently. With the cutoff $a/2$ and $a\to0$, $A^{\mathrm{orig}}=A$, but the missing contribution~(\ref{eq:DeltaH}) changes the six-wave vertex, $B^{\mathrm{orig}}=B+(3/2)\prod_{j=1}^6k_j$, and shifts the dispersion, $\omega_k^{\mathrm{orig}}=\omega_k-k^2$.

\textit{Effective six-wave amplitude.}---Both corrections, to $B^{\mathrm{orig}}$ and to $\omega_k^{\mathrm{orig}}$, are crucial because the effective six-wave vertex $V$ comprises the bare $B$ together with $A$ taken in the second order of perturbation theory, $V=AGA+B$, with $G$ the kelvon propagator~\cite{KozikSvistunov2004,KozikSvistunov2009}. The terms proportional to the large logarithm $\ln(1/ak)$ cancel in $V$ due to the integrability of the local induction approximation, which is leading in this parameter, and the Kelvin-wave cascade theory is based on the leading remaining term, which does not depend on $a$~\cite{KozikSvistunov2009}. To this accuracy, the change in $B$ contributes $-(3/2)\prod_{j=1}^6k_j$, and the shift of the dispersion, which enters through $G$, contributes $+(9/2)\prod_{j=1}^6k_j$. They conspire so that their sum, $3\prod_{j=1}^6k_j$, cancels the $q$-linear term of Ref.~\cite{Laurie2010}, as required by the rotational symmetry. A direct derivation of $V$ after Ref.~\cite{Laurie2010} but starting from the rotationally symmetric Hamiltonian~(\ref{eq:modes})--(\ref{eq:B}), carried out by Claude and presented in the Supplemental Material~\cite{SM}, shows this cancellation.

\textit{Locality of the cascade.}---In the LN scenario~\cite{LvovNazarenko2010}, the nonlocal processes that dominate the energy transfer involve two very long waves on the same side of the collision $q_1, q_2, k_3 \rightarrow k_4, k_5, k_6$, with $q_{1,2} \ll k_{3,4,5,6}$. The effective vertex of the original SHM is linear in the wave number of each of them, $V^{\mathrm{orig}}(q_1, q_2, k_3 \rightarrow k_4, k_5, k_6) \propto q_1 q_2$, so that $k_{3,4,5,6}$ scatter off one another at a rate set by the tilt of the line. Tilt symmetry eliminates the term $\propto q_1q_2$ in $V(q_1, q_2, k_3 \rightarrow k_4, k_5, k_6)$, in accordance with the argument of Ref.~\cite{KozikSvistunov2010symmetry}: symmetry allows long waves to affect short ones only through their curvature, so that the collision integral is indeed dominated by waves of comparable lengths.

This is, however, not evident for each scattering process separately. Consider the collision $q_1, q_2, k_3 \rightarrow q_4, q_5, k_6$ with four long waves of comparable length, $q_{1,2,4,5}\sim q\ll k_{3,6}$. Its vertex is controlled by the curvature of the long waves, $V(q_1, q_2, k_3 \rightarrow q_4, q_5, k_6)\sim (q_1^2q_2^2q_4^2q_5^2/q^4)\,k_3k_6$, and vanishes quadratically when any one of them becomes much longer than the others. Nonetheless, for the $17/5$ spectrum a naive dimensional estimate suggests that such collisions contribute $\propto q^{-3/5}$ to the collision integral, which diverges at $q\to0$. This divergence is eliminated by a pairwise cancellation between different processes: since the wave number change $k_6-k_3\approx(q_1^2+q_2^2-q_4^2-q_5^2)/2k_3$ is small, the collision $q_4, q_5, k_3 \rightarrow q_1, q_2, k_6'$, in which the long waves are exchanged, has the same probability $\propto V^2$ to leading order, but the opposite sign of change $k_6'-k_3\approx-(k_6-k_3)$, to which the divergent contributions are proportional through the difference of the occupation numbers, $n_{k_6}-n_{k_3}$, in the collision integral. The convergence of the collision integral has now been shown explicitly by a direct calculation carried out by AI (ChatGPT and Claude, with independent checks), presented in the Supplemental Material~\cite{SM}.

\textit{Discussion and outlook.}---Beyond resolving a long-standing controversy, this work demonstrates the potential of AI for critical reasoning, as opposed to merely performing requested mathematical calculations. Remarkably, in this example, AI kept in view both aspects of the controversy---the tilt-symmetry argument and the direct calculation---and worked toward resolving the paradox rather than siding with either argument.

In the context of the Hamiltonian theory of Kelvin waves and its most important application, the Kelvin-wave cascade, our findings provide a solid foundation for revisiting previous results. In particular, the coefficient relating the energy flux to the 17/5 spectrum has to be recalculated with the symmetry-respecting Hamiltonian.

Both experimentally and in symmetry-preserving numerical simulations, reliably distinguishing the $17/5$ spectrum from the $11/3$ spectrum and confirming the underlying mechanism remain key challenges. The SHM derived here and the counterintuitive pitfalls exposed by this work are essential for making decisive progress on the numerical front.

\begin{acknowledgments}
BVS acknowledges support from the Simons Foundation grant SFI-MPS-NFS-00006741-07 for the Simons Collaboration on New Frontiers in Superconductivity.
This work was supported in part by a grant of access to OpenAI models through the ChatGPT for Academic Researchers program.
\end{acknowledgments}

\bibliography{refs}

\end{document}


\title{Supplemental Material for ``Symmetry-Respecting Hamiltonian of Kelvin Waves: The Ultraviolet Origin of a Long-Standing Infrared Paradox''}
\author{Evgeny Kozik}
\affiliation{Physics Department, King's College London, Strand, London WC2R 2LS, UK}
\author{Boris V. Svistunov}
\affiliation{Department of Physics, University of Massachusetts, Amherst, MA 01003, USA}
\maketitle

\noindent\textit{This Supplemental Material was generated by Claude (Anthropic, Claude Opus 5.6), incorporating contributions from ChatGPT (OpenAI, GPT-6.2) and guidance from the authors. Its key steps were verified by the authors, and the detailed calculations were cross-validated between the two AI models and by numerical checks.}
\medskip

This Supplemental Material derives the statement of the main text that the finite difference $\Delta H$ between the geometric regularizations (the soft core and the arc-length cutoff) and the axial one changes the effective six-wave amplitude by exactly the linear term of Ref.~\cite{Laurie2010}. It also derives the violation of the conservation of $L_\perp$ by the axial cutoff. Section~\ref{sec:H} specifies the difference between the Hamiltonians. Sections~\ref{sec:modes} and~\ref{sec:exchange} introduce the wave amplitudes and eliminate the nonresonant four-wave interactions. Section~\ref{sec:LIA} proves the identity responsible for the cancellation of the leading logarithms, and Sec.~\ref{sec:result} derives the result. Section~\ref{sec:symmetry} explains why the linear term is absent for the geometric regularizations. Section~\ref{sec:direct} calculates the effective vertex explicitly for the rotationally symmetric Hamiltonian, following the steps of Ref.~\cite{Laurie2010}, and explains which parts of the earlier calculations~\cite{KozikSvistunov2004,KozikSvistunov2009,Laurie2010} are superseded. Section~\ref{sec:locality} proves that the collision integral of the kinetic equation is local. Section~\ref{sec:Lperp} shows how the axial cutoff violates the conservation of $L_\perp$, why the correction that restores it is unique, and why redefining $L_\perp$ does not help. Section~\ref{sec:Hinv} derives the expansion of the rotationally invariant Hamiltonian in the slope of the line, which is the central result of the Letter. Section~\ref{sec:numerics} presents numerical checks.

\section{Difference between the regularized Hamiltonians}
\label{sec:H}

We use the notation of the main text: $H_a$ is the soft-core Hamiltonian of Eq.~\mainHa, and $H_a^{\arc}$ and $H_a^{\orig}$ are the Hamiltonians of Eq.~\mainHsharp\ with the arc-length cutoff $\mathcal{C}_{\arc}$ and the axial cutoff $\mathcal{C}_{\orig}$, respectively. The latter defines the original standard Hamiltonian model (SHM) of the main text~\cite{KozikSvistunov2004,KozikSvistunov2009}. It is the cutoff implemented in the calculation of Ref.~\cite{Laurie2010}, where the integrals over the axial separation start at the core radius. The effective vertices obtained in Refs.~\cite{KozikSvistunov2004,KozikSvistunov2009,Laurie2010} are therefore those of the original SHM. As shown in the main text, for a smooth line and $a\to0$,
\begin{equation}
H_a-H_a^{\orig}=2\ln2\int dz\,\sqrt{1+|w'|^2}+\Delta H,\qquad
H_a^{\arc}-H_a^{\orig}=\Delta H,
\label{eq:S_matching}
\end{equation}
up to corrections that vanish with $a$. They are $\mathcal{O}\bigl((ak_{\max})^2\ln(1/ak_{\max})\bigr)$ in the first relation, where $k_{\max}$ is the largest wave number of interest, and $\mathcal{O}\bigl((ak_{\max})^2\bigr)$ in the second one. Their leading terms are derived in Sec.~\ref{sec:Lperp}. Here $\Delta H$ denotes the finite contribution~\mainDH\ of the main text, which the original SHM misses,
\begin{equation}
\Delta H=\int dz\,\sqrt{1+|w'|^2}\,\ln\!\left(1+|w'|^2\right)=\int dz\left[|w'|^2-\frac{1}{24}|w'|^6+\mathcal{O}(|w'|^8)\right].
\label{eq:S_DH}
\end{equation}
The first term in $H_a-H_a^{\orig}$ is proportional to the length of the line.

\section{Wave amplitudes}
\label{sec:modes}

As in the main text, the Hamiltonian is written in units of $\kappa/(4\pi)$, where $\kappa$ is the circulation quantum, and time in units of $4\pi/\kappa$. We expand $w=\sum_k w_k e^{ikz}$ for a line of unit length. The equation of motion $i\dot{w}=\delta H/\delta w^*$ becomes $i\dot{w}_k=\partial H/\partial w_k^*$. Up to sixth order,
\begin{equation}
H=\sum_k\omega_k|w_k|^2
+\frac14\sum_{1+2=3+4}A_{12}^{34}\,w_{k_1}w_{k_2}w_{k_3}^*w_{k_4}^*
+\frac1{36}\sum_{1+2+3=4+5+6}B_{123}^{456}\,w_{k_1}w_{k_2}w_{k_3}w_{k_4}^*w_{k_5}^*w_{k_6}^*,
\label{eq:S_modes}
\end{equation}
where the sums and the amplitudes $A$ and $B$ use the shorthand $1\equiv k_1$, $2\equiv k_2$, etc. We write $w_{k_1}$ in full, because $w_1$ denotes $w(z_1)$. The amplitudes are real and symmetric within the incoming and within the outgoing group of waves. We denote by $P_4$ and $P_6$ the products of all four or six wave numbers in the corresponding amplitude.

A local term $c_n\int dz\,|w'|^{2n}$ contributes $c_nP_{2n}$ to the coefficient in front of each product of $2n$ amplitudes. Comparing with Eq.~(\ref{eq:S_modes}), we find the contributions
\begin{equation}
\delta\omega_k=c_1k^2,\qquad
\delta A=4c_2P_4,\qquad
\delta B=36c_3P_6 .
\label{eq:S_rules}
\end{equation}
In ordinary units, the Hamiltonian is $\kappa H/(4\pi)$. Reference~\cite{Laurie2010} uses this Hamiltonian multiplied by $\kappa$ and the wave amplitudes $\kappa^{1/2}w_k$. The dynamics is the same, and the six-wave amplitude defined there equals $B/(4\pi\kappa)$ in our notation.

\section{Elimination of the nonresonant four-wave interactions}
\label{sec:exchange}

In one dimension, two waves can scatter into two only by keeping or exchanging their wave numbers. All other four-wave processes are nonresonant. They do not transfer energy by themselves, but two of them in succession contribute to the scattering of three waves into three. Consider the scattering of the incoming triple $\{k_i,k_j,k_l\}$ into the outgoing triple $\{k_r,k_m,k_n\}$ on resonance,
\begin{equation}
k_i+k_j+k_l=k_r+k_m+k_n,\qquad
\omega_i+\omega_j+\omega_l=\omega_r+\omega_m+\omega_n .
\label{eq:S_resonance}
\end{equation}
In the first step, waves $j$ and $l$ scatter into $r$ and a virtual wave with the wave number
\begin{equation}
p=k_j+k_l-k_r=k_m+k_n-k_i .
\label{eq:S_p}
\end{equation}
In the second step, the virtual wave and wave $i$ scatter into $m$ and $n$.

To find the amplitude of this process, let $f_p=\tfrac12\sum_{j,l,r}A_{jl}^{rp}\,w_{k_j}w_{k_l}w_{k_r}^*$ be the force that the four-wave interaction exerts on mode $p$. In $f_p$, the product $w_{k_j}w_{k_l}w_{k_r}^*$ oscillates at the frequency $\omega_j+\omega_l-\omega_r$, which differs from $\omega_p$ by
\begin{equation}
\Omega=\omega_j+\omega_l-\omega_r-\omega_p .
\end{equation}
The equation of motion $i\dot{w}_p=\omega_pw_p+f_p$ then has the forced solution $\delta w_p=f_p/\Omega$, understood separately for each term in $f_p$. In the frame rotating at the frequency of the force, the terms in the energy that contain $\delta w_p$ are $-\Omega|\delta w_p|^2+f_p^*\delta w_p+f_p\delta w_p^*$, and their sum is $|f_p|^2/\Omega$. By Eq.~(\ref{eq:S_resonance}), $\Omega$ has the same value for the factors $f_p$ and $f_p^*$, which describe the two steps. There are nine such contributions, one for each choice of the incoming wave $i$ and the outgoing wave $r$. We denote the sets of the incoming and of the outgoing waves by ``in'' and ``out''. Written in the form of the last term of Eq.~(\ref{eq:S_modes}), they give the effective amplitude
\begin{equation}
\Weff=B+Q,\qquad
Q=\sum_{i\in\mathrm{in},\;r\in\mathrm{out}}\frac{A_{jl}^{rp}\,A_{ip}^{mn}}{\omega_j+\omega_l-\omega_r-\omega_p}.
\label{eq:S_Weff}
\end{equation}
This is the effective vertex $V=AGA+B$ of the main text, where $G=1/(\omega-\omega_p)$ is the kelvon propagator at the frequency $\omega=\omega_j+\omega_l-\omega_r$~\cite{KozikSvistunov2009}. The same expression follows from the canonical transformation that removes the nonresonant four-wave terms from the Hamiltonian~\cite{Laurie2010}. The denominators do not vanish unless the scattering is trivial, i.e., unless an incoming wave coincides with an outgoing one (see Sec.~\ref{sec:LIA}).

\section{Cancellation of the leading logarithms}
\label{sec:LIA}

To leading order in the large logarithm $\Lambda=\ln(1/ak)$, where $k$ is a characteristic wave number, the Hamiltonian is that of the local induction approximation (LIA),
\begin{equation}
H_{\mathrm{LIA}}=2\Lambda\int dz\,\sqrt{1+|w'|^2}
=2\Lambda\int dz\left[1+\frac12|w'|^2-\frac18|w'|^4+\frac1{16}|w'|^6+\dots\right].
\end{equation}
Equation~(\ref{eq:S_rules}) then gives
\begin{equation}
\omega_k=\Lambda k^2,\qquad
A=-\Lambda P_4,\qquad
B=\frac92\,\Lambda P_6 .
\label{eq:S_LIA}
\end{equation}
In each term of $Q$, the product of the two four-wave amplitudes is $\Lambda^2p^2P_6$. The factor $P_6$ is common to all nine terms, so that
\begin{equation}
Q=\Lambda P_6\,\Sigma,\qquad
\Sigma=\sum_{i\in\mathrm{in},\;r\in\mathrm{out}}\frac{p^2}{k_j^2+k_l^2-k_r^2-p^2}.
\label{eq:S_Sigma}
\end{equation}

\textit{Identity.}---For any nontrivial scattering that conserves $\sum k$ and $\sum k^2$,
\begin{equation}
\Sigma=-\frac92 .
\label{eq:S_identity}
\end{equation}

\textit{Proof.}---Using Eq.~(\ref{eq:S_p}), we factorize the denominator,
\begin{equation}
k_j^2+k_l^2-k_r^2-p^2=-2(k_r-k_j)(k_r-k_l).
\label{eq:S_factor}
\end{equation}
It vanishes only if $k_r$ coincides with $k_j$ or $k_l$. We introduce the polynomials $f_{\mathrm{in}}(x)=\prod_{i\in\mathrm{in}}(x-k_i)$ and $f_{\mathrm{out}}(x)=\prod_{r\in\mathrm{out}}(x-k_r)$. Conservation of $\sum k$ and $\sum k^2$ means that their coefficients at $x^2$ and at $x$ coincide, so that they differ only by a constant,
\begin{equation}
f_{\mathrm{in}}(x)-f_{\mathrm{out}}(x)=D,\qquad D=k_rk_mk_n-k_ik_jk_l .
\end{equation}
Since $f_{\mathrm{out}}(k_r)=0$, we have $(k_r-k_i)(k_r-k_j)(k_r-k_l)=f_{\mathrm{in}}(k_r)=D$ for every $r\in\mathrm{out}$. The constant $D$ is nonzero for nontrivial scattering, because otherwise $f_{\mathrm{in}}(x)=f_{\mathrm{out}}(x)$ and the two triples are the same. Therefore, $1/[(k_r-k_j)(k_r-k_l)]=(k_r-k_i)/D$. With $K=\sum_{i\in\mathrm{in}}k_i$ and $p=K-k_i-k_r$, the sum becomes
\begin{equation}
\Sigma=-\frac{1}{2D}\sum_{i\in\mathrm{in},\;r\in\mathrm{out}}(k_r-k_i)(K-k_i-k_r)^2 .
\end{equation}
We now use
\begin{equation}
(k_r-k_i)(K-k_i-k_r)^2=K^2(k_r-k_i)-2K(k_r^2-k_i^2)
+k_r^3-k_i^3+k_r^2k_i-k_rk_i^2 .
\end{equation}
Summed over $i$ and $r$, the first two terms vanish by the conservation laws. So do the last two, because $\sum_rk_r^2\sum_ik_i=\sum_rk_r\sum_ik_i^2$. The cubic terms give $3\left(\sum_{r}k_r^3-\sum_{i}k_i^3\right)=9D$. The last equality follows from Newton's identity, by which $\sum k^3$ equals three times the product of the three wave numbers plus a function of $\sum k$ and $\sum k^2$. Hence $\Sigma=-9D/(2D)=-9/2$. $\blacksquare$

Equations~(\ref{eq:S_LIA})--(\ref{eq:S_identity}) give
\begin{equation}
Q=-\frac92\,\Lambda P_6=-B .
\label{eq:S_Q}
\end{equation}
The bare and exchange contributions thus cancel, $\Weff=0$, as they must because the LIA dynamics is integrable and does not support a cascade~\cite{Svistunov1995,KozikSvistunov2004}. In particular, a term proportional to the length of the line, such as the first term in Eq.~(\ref{eq:S_matching}), only shifts $\Lambda$ and does not contribute to $\Weff$.

\section{Change of the effective amplitude}
\label{sec:result}

We now include $\Delta H$. By Eqs.~(\ref{eq:S_DH}) and~(\ref{eq:S_rules}), it changes the dispersion and the bare amplitudes by
\begin{equation}
\delta\omega_k=k^2,\qquad
\delta A=0,\qquad
\delta B=-\frac32\,P_6 .
\label{eq:S_shifts}
\end{equation}
The change of the dispersion is proportional to $k^2$ and therefore does not displace the resonance~(\ref{eq:S_resonance}) at leading order. It replaces $\Lambda$ by $\Lambda+1$ in the denominators of $Q$, but there is no matching change of the four-wave amplitudes in the numerators:
\begin{equation}
\delta Q=-\frac92\,P_6\left(\frac{\Lambda^2}{\Lambda+1}-\Lambda\right)
=\frac92\,P_6+\mathcal{O}(\Lambda^{-1}).
\label{eq:S_dQ}
\end{equation}
The amplitudes $\omega$ and $A$ also contain nonlogarithmic parts. They are the same for all three regularizations once the shifts above are taken into account, and their interplay with $\delta\omega_k$ contributes only at order $\Lambda^{-1}$. Adding the two contributions, we obtain
\begin{equation}
\Weff_a-\Weff_a^{\orig}=\delta B+\delta Q
=3P_6+\mathcal{O}(\Lambda^{-1}) .
\label{eq:S_result}
\end{equation}
By Eq.~(\ref{eq:S_matching}), $\Weff_a^{\arc}-\Weff_a^{\orig}$ has the same value. The larger contribution, $\delta Q$, comes from the dispersion. The bare six-wave correction has the opposite sign and is three times smaller.

The difference~(\ref{eq:S_result}) is proportional to the product of all six wave numbers and is therefore linear in the wave number of any long wave. Section~\ref{sec:symmetry} shows that $\Weff_a$ itself has no such linear term when one of the waves is long. With the axial cutoff, the amplitude in this limit is therefore
\begin{equation}
\Weff_a^{\orig}\to-3P_6 ,
\label{eq:S_LLNR}
\end{equation}
which is the asymptotic form found in Ref.~\cite{Laurie2010} [Eq.~(31) there]. In the notation of that work, it reads $-3P_6/(4\pi\kappa)$.

\section{Absence of the linear term for a geometric regularization}
\label{sec:symmetry}

An infinitesimal rotation of the vortex line by an angle $\theta$ about the $y$ axis changes $w$ by
\begin{equation}
\delta w=\theta\,(z+xw').
\label{eq:S_tilt}
\end{equation}
The first term tilts the line as a whole. It is the limiting form of a wave with a vanishing wave number $q$. The Hamiltonian $H_a$ is exactly invariant under rotations, so that $\{H_a,J\}=0$, where $\{\cdot,\cdot\}$ is the Poisson bracket [Eq.~(\ref{eq:S_bracket})] and $J=J_1+J_3$ is the generator of the rotation~(\ref{eq:S_tilt}),
\begin{equation}
J_1=2\int dz\,z\,y,\qquad J_3=2\int dz\,x\,x'\,y .
\end{equation}

We apply to both $H_a$ and $J$ the canonical transformation that removes the nonresonant four-wave terms in the vicinity of a given resonance $q,k_2,k_3\to k_4,k_5,k_6$ with one long wave, $q\ll k_{2,\dots,6}$. The transformation is regular there: for a nontrivial resonance, all nine denominators in Eq.~(\ref{eq:S_Weff}) are bounded away from zero. The transformed quantities, denoted by primes, satisfy $\{H',J'\}=0$ in each order in the wave amplitudes. In the fifth order,
\begin{equation}
\{H_2',J_1\}+\{H_1',J_3'\}+\{H_0,J_5'\}=0 .
\label{eq:S_Ward}
\end{equation}
Consider in this equation the product of the amplitudes of the five short waves $k_{2,\dots,6}$, with the wave numbers and frequencies satisfying the resonance conditions at $q=0$.
\begin{enumerate}
\item The last term is proportional to the frequency mismatch of the five waves, which is zero.
\item The second term contains only those four-wave amplitudes that also appear in Eq.~(\ref{eq:S_Weff}). The transformation has removed them from $H_1'$.
\item In the first term, $J_1$ replaces the long wave by the uniform tilt $\delta w\propto z$, which amounts to differentiating the coefficient of $H_2'$, i.e., the effective amplitude, with respect to $q$ at $q=0$.
\end{enumerate}
It follows that $\partial\Weff_a/\partial q=0$ at $q=0$. The amplitude itself also vanishes at $q=0$, because a uniform displacement of the line does not change its energy. Therefore,
\begin{equation}
\Weff_a=o(q),\qquad q\to0 .
\label{eq:S_soft}
\end{equation}
The least regular terms in the amplitudes are of the form $q^2\ln|q|$, and they do not affect this conclusion. For the arc-length cutoff, the same result holds in the limit $a\to0$, in which $H_a^{\arc}$, reduced to an explicit functional of $w$ (Sec.~\ref{sec:Lperp}), differs from $H_a$ only by a term proportional to the length of the line. The argument is formulated directly for the normal modes $w_k$, defined relative to a straight axis. It uses only the invariance of the Hamiltonian under rotations and therefore does not apply to the axial cutoff.

\section{Effective vertex of the rotationally symmetric Hamiltonian}
\label{sec:direct}

Following Laurie \textit{et al.}~\cite{Laurie2010}, we now calculate the effective vertex $V$ explicitly, but for the rotationally symmetric Hamiltonian $H_a$. The previous calculations~\cite{KozikSvistunov2004,KozikSvistunov2009,Laurie2010} were based on the original SHM, in which both the dispersion and the six-wave vertex are incorrect (Sec.~\ref{sec:result}). Their results for $V$ are therefore superseded, irrespective of the details of each calculation. There are nevertheless two reasons to follow the steps of Ref.~\cite{Laurie2010}. First, it was pointed out there that the resonant manifold of the full dispersion is shifted from that of the LIA, which must be taken into account once the terms proportional to the large logarithm cancel. This observation does not depend on the regularization and applies to $H_a$ as well. Second, the comparison shows at which steps the two models differ. For this purpose, we also give the results for the axial cutoff $a/2$, which corresponds to the core radius $a_0=a/2$ in Ref.~\cite{Laurie2010}.

\textit{Step 1: dispersion and bare vertices.}---As in Ref.~\cite{Laurie2010}, we introduce an auxiliary length $\ell$, which drops out of the final result, and the large logarithm
\begin{equation}
\Lambda_\ell=\ln\frac{2\ell}{a}-\gamma-\frac32 .
\end{equation}
For the axial cutoff, the vertices are given by Eqs.~\mainVertices\ of the main text with $\rho$ replaced by $x$ and the lower limit $a/2$. After the products of sines are expanded into cosines, all integrals have the form
\begin{equation}
\int_{a/2}^{\infty}\frac{dx}{x^{n+1}}\,\cos Kx\;\to\;
\frac{(-1)^{n/2}K^n}{n!}\left[\Lambda_\ell+\frac32+\sum_{m=1}^{n}\frac1m-\ln(|K|\ell)\right],\qquad n=2,4,6,
\label{eq:S_FP}
\end{equation}
where $K$ is a linear combination of the wave numbers. The terms with inverse powers of $a$ cancel in the vertices, and the terms that vanish at $a\to0$ are omitted. By Eq.~(\ref{eq:S_shifts}), the soft core adds $k^2$ to the dispersion and $-\frac32P_6$ to $B$. The result is
\begin{align}
\omega_k&=k^2\left[\Lambda_\ell-\ln(|k|\ell)+\underline{1}\right],\nonumber\\
A&=-\Lambda_\ell P_4-\tfrac14\left(5P_4+\mathcal F\right),\label{eq:S_step1}\\
B&=\tfrac92\Lambda_\ell P_6+\tfrac98\left(7P_6-\mathcal G\right)-\underline{\tfrac32P_6},\nonumber
\end{align}
where $\mathcal F$ and $\mathcal G$ collect the terms of Eq.~(\ref{eq:S_FP}) with $\ln(|K|\ell)$. The two underlined terms are absent for the axial cutoff. Without them, Eq.~(\ref{eq:S_step1}) coincides with Eqs.~(21)--(23) of Ref.~\cite{Laurie2010} up to the normalization explained in Sec.~\ref{sec:modes}. In particular, we have verified numerically that $\mathcal F$ and $\mathcal G$ are the functions given in Eqs.~(A7) and~(A8) there. The four-wave vertex is thus the same in the two models, while the dispersion and the six-wave vertex of the original SHM are incorrect. A different choice of the cutoff does not help. For example, the axial cutoff $a/(2e)$ increases $\Lambda_\ell$ by one. This would reproduce the dispersion but change the four-wave vertex to $A-P_4$.

\textit{Step 2: effective vertex.}---We write $\omega_k=\Lambda_\ell k^2+\omega_k^{(1)}$, $A=-\Lambda_\ell P_4+A^{(1)}$, and $B=\frac92\Lambda_\ell P_6+B^{(1)}$ and expand Eq.~(\ref{eq:S_Weff}) in $1/\Lambda_\ell$,
\begin{equation}
V=\Lambda_\ell V^{(0)}+V^{(1)}+\mathcal O(\Lambda_\ell^{-1}).
\end{equation}
By Eq.~(\ref{eq:S_identity}), $V^{(0)}=0$ on the LIA resonant manifold, where the sums of $k$ and of $k^2$ are conserved. This manifold can be parametrized as~\cite{Laurie2010}
\begin{equation}
k_1=k_6+\delta,\qquad k_4=k_2+k_3-k_5+\delta,\qquad
\delta=\frac{(k_5-k_2)(k_3-k_5)}{k_2+k_3-k_5-k_6},
\label{eq:S_manifold}
\end{equation}
where $k_1,k_2,k_3$ are the incoming and $k_4,k_5,k_6$ the outgoing wave numbers. The remaining term is the sum of four contributions,
\begin{equation}
V^{(1)}=B^{(1)}+Q_A+Q_\omega+S .
\label{eq:S_four}
\end{equation}
Let $A_1$ and $A_2$ be the two four-wave amplitudes in a term of $Q$, $p$ the wave number of the virtual wave in it, and $\Omega=\Lambda_\ell\Omega^{(0)}+\Omega^{(1)}$ its denominator. Then
\begin{equation}
Q_A=\sum_{i\in\mathrm{in},\;r\in\mathrm{out}}\frac{A_1^{(0)}A_2^{(1)}+A_1^{(1)}A_2^{(0)}}{\Omega^{(0)}},\qquad
Q_\omega=-\sum_{i\in\mathrm{in},\;r\in\mathrm{out}}\frac{A_1^{(0)}A_2^{(0)}\,\Omega^{(1)}}{\bigl[\Omega^{(0)}\bigr]^2},
\end{equation}
where $A^{(0)}=-P_4$. As in Ref.~\cite{Laurie2010}, $1/\Omega$ is averaged over the two forms of the denominator, $\omega_j+\omega_l-\omega_r-\omega_p$ and $\omega_m+\omega_n-\omega_i-\omega_p$, which coincide only on the exact resonance. The choice between them affects how the result is divided between $Q_\omega$ and $S$, but not their sum. The last contribution, $S$, arises because the exact resonant manifold is displaced from Eq.~(\ref{eq:S_manifold}) by an amount of order $1/\Lambda_\ell$, whereas $\Lambda_\ell V^{(0)}$ vanishes only on the LIA manifold~\cite{Laurie2010}. The momentum conservation allows us to shift $k_1$ and $k_4$ together, which gives
\begin{equation}
S=\frac{\sum_{i\in\mathrm{in}}\omega_i^{(1)}-\sum_{r\in\mathrm{out}}\omega_r^{(1)}}{2(k_4-k_1)}\left(\frac{\partial}{\partial k_1}+\frac{\partial}{\partial k_4}\right)V^{(0)} .
\label{eq:S_S}
\end{equation}
The underlined terms in Eq.~(\ref{eq:S_step1}) enter $V^{(1)}$ in two places only. They add $-\frac32P_6$ to $B^{(1)}$ and $+\frac92P_6$ to $Q_\omega$, because they contribute $\Omega^{(0)}$ to $\Omega^{(1)}$ and the sum~(\ref{eq:S_Sigma}) is then given by Eq.~(\ref{eq:S_identity}). They do not change $S$, because $\sum k^2$ is conserved on the LIA manifold.

\textit{Shift of the resonant manifold.}---The contribution $S$ deserves a separate comment, because it is missing in the expansion of the effective vertex in Ref.~\cite{KozikSvistunov2009} [Eq.~(50) there]. In that work, the leading term $V^{(0)}$ was set to zero because the LIA dynamics is integrable. However, $V^{(0)}$ vanishes only when both $\sum k$ and $\sum k^2$ are conserved, whereas the scattering conserves the full energy $\sum\omega_k$. On the exact resonance,
\begin{equation}
\sum_{i\in\mathrm{in}}k_i^2-\sum_{r\in\mathrm{out}}k_r^2=-\frac{1}{\Lambda_\ell}\left[\sum_{i\in\mathrm{in}}\omega_i^{(1)}-\sum_{r\in\mathrm{out}}\omega_r^{(1)}\right],
\end{equation}
so that $V^{(0)}\sim1/\Lambda_\ell$ and the product $\Lambda_\ell V^{(0)}$ is of the same order as $V^{(1)}$. This was pointed out in Ref.~\cite{Laurie2010} [Eqs.~(29) and~(32e) there]. One can either evaluate $\Lambda_\ell V^{(0)}$ on the exact resonance or, as here, use the LIA manifold and add $S$. The contribution is not small in general. For example, for $H_a$, the incoming triple $\{0.9,-0.4,0.7\}$, and $k_r=0.2$, we find $V^{(1)}/P_6=-0.272$, of which $S/P_6=0.736$. The effective vertex evaluated directly on the exact resonance at finite $a$ approaches this value of $V^{(1)}/P_6$: it is $-0.250$ at $a=10^{-8}$ and $-0.268$ at $a=10^{-40}$. Without $S$, the limit would be $-1.008$. The shift comes entirely from the terms $k^2\ln|k|$ in the dispersion. A term proportional to $k^2$ does not contribute to it, because $\sum k^2$ is conserved on the LIA manifold. The contribution $S$ is therefore the same for $H_a$ and for the axial cutoff.

\textit{Status of the earlier results.}---The effective vertex calculated in Ref.~\cite{KozikSvistunov2004} is incorrect for three reasons. It is based on the original SHM, it neglects the constant $C_0$ in the dispersion $\omega_k\propto k^2[\ln(1/ka)+C_0]$, and, as pointed out in Ref.~\cite{Laurie2010}, it does not include the shift of the resonant manifold. The second point was corrected in Ref.~\cite{KozikSvistunov2009}, but the constant $C_0$ given there is that of the original SHM, and the other two points remained. The coefficient that relates the energy flux to the amplitude of the spectrum, estimated in Ref.~\cite{KozikSvistunov2004} and quoted in Ref.~\cite{KozikSvistunov2009}, is superseded as well and has to be recalculated with the vertex $V$ of the Hamiltonian $H_a$. The calculation of Ref.~\cite{Laurie2010} takes both $C_0$ and the shift of the manifold into account and, as we show below, is correct for the original SHM in the limit of one long wave. Its result for $V$, including the $q$-linear term, is a property of that model and not of the vortex line. The scaling $V\propto k^6$ is the same in all these calculations, and so is the spectrum $n_k\propto k^{-17/5}$ that follows from it if the cascade is local.

\textit{Step 3: one long wave.}---Consider the collision $k_1,k_2,q\to k_4,k_5,k_6$ with $q\ll k_{1,2,4,5,6}$. We set $k_3=q\to0$ in Eq.~(\ref{eq:S_manifold}) and keep the other wave numbers fixed. Each term in Eq.~(\ref{eq:S_four}), divided by $P_6$, then has a finite limit. We choose $k_2$ as the unit of the wave number and $\ell=1/k_2$. On the manifold~(\ref{eq:S_manifold}), the limit is a function of $x=k_5/k_2$ and $y=k_6/k_2$ of the form
\begin{equation}
R_0+\sum_{n}R_n(x,y)\,\ln|K_n(x,y)| ,
\label{eq:S_logform}
\end{equation}
where $R_n$ are rational functions and $K_n$ are irreducible polynomials: $x$, $y$, $1-x$, $1-y$, $x+y$, $1-x-y$, $x^2+y-1$, $x+y^2-1$, $x^2+xy+y^2-1$, and $x^2+xy+y^2-x-y$. We have obtained all of them in exact form with computer algebra. The individual functions $R_n$ are lengthy, but in the sum of the four contributions each of them vanishes identically. Only the constants $R_0$ remain:
\begin{center}
\setlength{\tabcolsep}{8pt}\renewcommand{\arraystretch}{1.25}\begin{tabular}{lccccc}
\hline\hline
 & $B^{(1)}/P_6$ & $Q_A/P_6$ & $Q_\omega/P_6$ & $S/P_6$ & $V^{(1)}/P_6$\\
\hline
Axial cutoff & $\frac{57}{8}$ & $-\frac{81}{8}$ & $0$ & $0$ & $-3$\\[2pt]
Soft core, $H_a$ & $\frac{45}{8}$ & $-\frac{81}{8}$ & $\frac{36}{8}$ & $0$ & $0$\\
\hline\hline
\end{tabular}
\end{center}
The first line reproduces the result of Ref.~\cite{Laurie2010}, $V\to-3P_6$ in our units [Eq.~(31) there], which is thus correct for the original SHM. The second line shows that the $q$-linear term is absent for the rotationally symmetric Hamiltonian, for any values of the other wave numbers, in agreement with Sec.~\ref{sec:symmetry}. The two corrections, to the six-wave vertex and to the dispersion, account for the whole difference.

\textit{Step 4: two and four long waves.}---Reference~\cite{Laurie2010} also lists the contributions separately in two other limits [Eqs.~(B11) and~(32) there]. The first one is the collision $q_1,k_2,k_3\to q_4,k_5,k_6$ with two long waves in different triples, $q_{1,4}\ll k_{2,3,5,6}$, so that $k_5\to k_2$ and $k_6\to k_3$. The second one is the collision $q_1,q_2,k_3\to q_4,q_5,k_6$ with four long waves, $q_{1,2,4,5}\ll k_{3,6}$. When $|q_2|,|q_5|\ll|q_1|\approx|q_4|\ll k_3$, our calculation gives, with $x=q_4/k_3$ and $\ell=1/k_3$,
\begin{center}
\setlength{\tabcolsep}{8pt}\renewcommand{\arraystretch}{1.25}\begin{tabular}{lccccc}
\hline\hline
 & $B^{(1)}/P_6$ & $Q_A/P_6$ & $Q_\omega/P_6$ & $S/P_6$ & $V^{(1)}/P_6$\\
\hline
Axial cutoff & $3$ & $-3+\ln|x|$ & $-3-\frac12\ln|x|$ & $-\frac12\ln|x|$ & $-3$\\[2pt]
Soft core, $H_a$ & $\frac32$ & $-3+\ln|x|$ & $\frac32-\frac12\ln|x|$ & $-\frac12\ln|x|$ & $0$\\
\hline\hline
\end{tabular}
\end{center}
These limits were identified by evaluating the four contributions numerically. In the first line, each of them agrees with Eq.~(32) of Ref.~\cite{Laurie2010}. For the first collision, with a finite ratio of $k_2$ and $k_3$, the contributions for the axial cutoff agree with Eq.~(B11) there, if the prefactor $1/48$ in Eq.~(B11c) is replaced by $1/12$. This is a misprint: only with $1/12$ do the contributions add up to the stated total and have the limit~(32d) at $x\to0$. The sum is again $-3$ for the axial cutoff and $0$ for $H_a$, and the same holds for two long waves in the same triple, $q_1,q_2,k_3\to k_4,k_5,k_6$.

If all four long waves are of comparable length, $q_{1,2,4,5}\sim q$, $V^{(1)}/P_6$ does not reduce to a constant. The derivation of Eq.~(B12) in Ref.~\cite{Laurie2010} uses the relation $q_1\to q_4$ (in our notation), which holds only if $|q_2|$ and $|q_5|$ are much smaller than $|q_4|$. For $k_3=1$, $q_1=q$, $q_2=2q$, and $q_4=q/2$, we find $0.2947$ for $H_a$ and $-2.7053$ for the axial cutoff as $q\to0$. The difference of $3$ is exact at this order for all wave numbers. The residual value is not a $q$-linear term: when one of the waves becomes much longer than the other five, $V^{(1)}/P_6$ for $H_a$ vanishes.

\section{Locality of the Kelvin-wave cascade}
\label{sec:locality}

We now show by a direct calculation that the kinetic equation with the vertex $V$ of the Hamiltonian $H_a$ is local for the spectrum $n_k\propto|k|^{-17/5}$, in agreement with the symmetry argument of Ref.~\cite{KozikSvistunov2010symmetry}. According to that argument, long waves can affect short ones only through their curvature, which is dominated by large wave numbers for this spectrum. In the explicit calculation, the difficulty is that the collision integral does not converge absolutely for this spectrum, even though $V$ has no $q$-linear term. The divergence comes from processes with four long waves, and it is removed by a cancellation between different processes.

\subsection{Kinetic equation and statement of the result}

As before, $\{k_1,k_2,k_3\}$ is the incoming and $\{k_4,k_5,k_6\}$ the outgoing triple. We consider the leading order in the large logarithm. The vertex is then $V=V^{(1)}$ (Sec.~\ref{sec:direct}), and the resonance conditions are those of the LIA manifold. The occupation numbers $n_k=\langle|w_k|^2\rangle$ change at the rate
\begin{equation}
\dot n_{k_1}=\mathrm{St}_{k_1}[n]=c\int dk_2\cdots dk_6\,V^2\,\prod_{j=1}^6n_{k_j}\left[\sum_{i\in\mathrm{in}}\frac1{n_{k_i}}-\sum_{r\in\mathrm{out}}\frac1{n_{k_r}}\right]\delta(\textstyle\sum k)\,\delta(\sum k^2),
\label{eq:S_St}
\end{equation}
where $c>0$ is a constant and the arguments of the delta functions are the differences between the sums over the incoming and over the outgoing waves. We set $\beta=17/5$. For any function $\varphi$, let $D_\varphi=\sum_{i\in\mathrm{in}}\varphi(k_i)-\sum_{r\in\mathrm{out}}\varphi(k_r)$. We denote by $K$ and $m$ the largest and the smallest of the six $|k_j|$, and by $d\mu$ the measure $\delta(\sum k)\,\delta(\sum k^2)\prod_{j=1}^6dk_j$. The letter $c'$ stands for constants that may differ from one formula to another.

Processes with waves of very different lengths are written with $q$ for the long waves and $k$ for the short ones, as in the main text. Inequalities such as $q\ll k$ refer to the magnitudes of the wave numbers.

\textit{Result.}---Suppose that $n_k$ is even in $k$, follows $|k|^{-\beta}$ at $|k|\gg k_-$, and saturates at $|k|\lesssim k_-$, as, e.g., $n_k\propto(k^2+k_-^2)^{-\beta/2}$. Let the range of wave numbers be bounded from above by a smooth cutoff at $k_+$ that treats all six waves equally. Then,
\begin{enumerate}
\item the integral~(\ref{eq:S_St}) converges absolutely for any $k_->0$;
\item after the exchange of the incoming and outgoing triples is taken into account, the contribution to $\mathrm{St}_k$ of the processes with $m/K<\epsilon$ tends to zero at $\epsilon\to0$ uniformly in $k_-$ and $k_+$, so that the spectrum at wave numbers below $\epsilon k$ does not affect $\mathrm{St}_k$;
\item $\mathrm{St}_k\to0$ when $k_-\to0$ and $k_+\to\infty$, i.e., $n_k\propto|k|^{-17/5}$ is a stationary solution.
\end{enumerate}

\subsection{Origin of the divergence and its cancellation}

\textit{One long wave.}---Consider the collision $q,k_2,k_3\to k_4,k_5,k_6$ with $q\ll k_{2,\dots,6}$. Tilt symmetry eliminates the term $\propto q$ in $V(q,k_2,k_3\to k_4,k_5,k_6)$, so that $V\propto q^2$ up to logarithms. The integrand of Eq.~(\ref{eq:S_St}) then behaves as $q^4n_q\propto q^{3/5}$, which is integrable. In the original SHM, $V^{\orig}\propto q$, the integrand is proportional to $q^{-7/5}$, and the integral diverges, as found in Ref.~\cite{Laurie2010}.

\textit{Two long waves.}---The strongest divergence in the original SHM comes from two long waves on the same side of the collision, $q_1,q_2,k_3\to k_4,k_5,k_6$ with $q_{1,2}\ll k_{3,4,5,6}$~\cite{Laurie2010}. These processes dominate the energy transfer in the scenario of Ref.~\cite{LvovNazarenko2010}. The effective vertex is linear in the wave number of each long wave,
\begin{equation}
V^{\orig}(q_1,q_2,k_3\to k_4,k_5,k_6)\to-3\,q_1q_2\,k_3k_4k_5k_6,
\end{equation}
so that $k_{3,4,5,6}$ scatter off one another at a rate set by the tilt of the line, and the integrand is proportional to $|q_1q_2|^{-7/5}$. For $H_a$, tilt symmetry eliminates the term $\propto q_1q_2$, and with it this effective four-wave coupling. The bound~(\ref{eq:S_bound1}) derived below shows that $V/P_6$ vanishes at least as fast as the smaller of $|q_1|$ and $|q_2|$, up to a logarithm, for any ratio of the two, because $D$ in Eq.~(\ref{eq:S_Hdef}) remains finite. The integral over $q_1$ and $q_2$ therefore converges. If the long waves are on different sides, $q_1,k_2,k_3\to q_4,k_5,k_6$, then $V/P_6$ vanishes for $H_a$ as well (Sec.~\ref{sec:direct}), and the integral converges.

\textit{Four long waves.}---Consider now the collision $q_1,q_2,k_3\to q_4,q_5,k_6$ with four long waves of comparable length, $q_{1,2,4,5}\sim q\ll k_{3,6}$. By energy conservation, the wave number of the short kelvon changes only slightly,
\begin{equation}
k_6-k_3\approx\frac{q_1^2+q_2^2-q_4^2-q_5^2}{2k_3}\sim\frac{q^2}{k_3}.
\label{eq:S_dk}
\end{equation}
The ratio $V/P_6$ does not vanish in this limit (Sec.~\ref{sec:direct}), so that $V$ is of the order of the product of all the wave numbers. This does not contradict the rotational symmetry, which requires $V/P_6$ to vanish when one wave is much longer than all the others. For four long waves, the ratio depends only on the ratios of $q_1$, $q_2$, $q_4$, and $q_5$. We have verified numerically, for several sets of wave numbers, that it vanishes linearly when any one of the four becomes much smaller than the other three, i.e., that $V$ is then quadratic in this wave number. Both properties are captured by the estimate
\begin{equation}
V(q_1,q_2,k_3\to q_4,q_5,k_6)\sim \frac{q_1^2q_2^2q_4^2q_5^2}{q^4}\,k_3k_6 ,
\label{eq:S_curv}
\end{equation}
in which each long wave enters through its curvature. It applies when the long waves are comparable or one of them is much longer than the others. If two of them are much longer, $V$ vanishes as well, but Eq.~(\ref{eq:S_curv}) may underestimate it. For example, when $q_2$ and $q_5$ decrease together, $V/P_6$ is proportional to their first power rather than to $q_2q_5$. The corrections due to the finite wavelength of the long waves are controlled by the denominators in Eq.~(\ref{eq:S_Weff}), which all contain the same factor $D$, the difference between the products of the outgoing and of the incoming wave numbers. As we show below, $V^{(1)}/P_6=\mathcal H/D$, where $\mathcal H$ has no denominators [Eqs.~(\ref{eq:S_Hdef}) and~(\ref{eq:S_Hnum})]. For $q,k_2,k_3\to k_4,k_5,k_6$ and $q_1,q_2,k_3\to k_4,k_5,k_6$, $D$ is finite and the corrections are small. For $q_1,k_2,k_3\to q_4,k_5,k_6$ with $q_{1,4}\sim q$, $D\sim q$, whereas $\mathcal H$ is of order $q^2$, and $V/P_6$ still vanishes. For $q_1,q_2,k_3\to q_4,q_5,k_6$, both $D$ and $\mathcal H$ are of order $q^2$, and their ratio is of order one. The vertex is calculated explicitly for this case in a separate subsection below.

We now estimate the contribution of such collisions at a fixed $k_3$. For comparable long waves, the square of the vertex gives $V^2\sim q^8$. The collision integral~(\ref{eq:S_St}) also contains the product of the occupation numbers and the bracket, i.e., the difference between the gain and the loss. For the collision $q_1,q_2,k_3\to q_4,q_5,k_6$, it can be written identically as
\begin{align}
&n_{q_4}n_{q_5}n_{k_6}\,(n_{q_1}n_{q_2}+n_{q_1}n_{k_3}+n_{q_2}n_{k_3})-n_{q_1}n_{q_2}n_{k_3}\,(n_{q_4}n_{q_5}+n_{q_4}n_{k_6}+n_{q_5}n_{k_6})\nonumber\\
&\quad=n_{q_1}n_{q_2}n_{q_4}n_{q_5}\,(n_{k_6}-n_{k_3})+n_{k_3}n_{k_6}\bigl[n_{q_4}n_{q_5}(n_{q_1}+n_{q_2})-n_{q_1}n_{q_2}(n_{q_4}+n_{q_5})\bigr].
\label{eq:S_gainloss}
\end{align}
The first term contains the large occupation numbers of all four long waves. The gain of short kelvons with the wave number $k_3$ from $k_6$ and their loss to $k_6$ nearly compensate each other in it, because $k_6$ is close to $k_3$. This term is therefore proportional to the change of the wave number of the short kelvon,
\begin{equation}
n_{q_1}n_{q_2}n_{q_4}n_{q_5}\,(n_{k_6}-n_{k_3})\approx n_{q_1}n_{q_2}n_{q_4}n_{q_5}\,\frac{dn_k}{dk}\bigg|_{k=k_3}(k_6-k_3)\sim q^{2-4\beta}.
\label{eq:S_four_long}
\end{equation}
Since the phase space of the three independent long waves is $q^3$, its contribution to the collision integral is
\begin{equation}
q^{3+8+2-4\beta}=q^{-3/5}.
\end{equation}
The second term in Eq.~(\ref{eq:S_gainloss}) contains only three occupation numbers of long waves. Its contribution is of order $q^{3+8-3\beta}=q^{4/5}$ and converges without any cancellation. The divergence thus comes only from the first term. The integral of the absolute value therefore diverges at $q\to0$.

\textit{Cancellation.}---The divergent contribution~(\ref{eq:S_four_long}) changes sign together with $k_6-k_3$. Consider now the collision $q_4,q_5,k_3\to q_1,q_2,k_6'$, in which the long waves are exchanged. To leading order, the vertex and the occupation numbers of the long waves remain the same, because $V$ is symmetric with respect to the interchange of the incoming and outgoing triples, but $k_6'-k_3\approx-(k_6-k_3)$. The two divergent contributions therefore cancel. The second term in Eq.~(\ref{eq:S_gainloss}) changes sign as well and also cancels to leading order. What remains is smaller by a factor of order $q/k_3$, i.e., of order $q^{2/5}$, and the integral converges. We have checked this numerically. For example, for $k_3=1$, $q_1=q$, $q_2=2q$, and $q_4=q/2$, the sum of the two contributions divided by the magnitude of one of them is $0.545\,q$ at $q=10^{-2}$ and $0.500\,q$ at $q=10^{-5}$. The remainder of order $q$ is odd in the long wave numbers. If one also averages over the simultaneous reversal of their signs, the sum becomes $4.30\,q^2$ in this example, so that the remaining contribution is of order $q^{7/5}$.

This cancellation requires only the conservation laws, the symmetry of $V$ with respect to the interchange of the incoming and outgoing triples, and the fact that $n_k$ depends only on $|k|$. These are general properties of the collision integral rather than additional conditions specific to Kelvin waves, and the cancellation takes place in the original SHM as well. What distinguishes the two cases, and thus decides whether the cascade is local, is the rotational symmetry. In the original SHM, the collisions $q,k_2,k_3\to k_4,k_5,k_6$ and $q_1,q_2,k_3\to k_4,k_5,k_6$ remain divergent. The rest of this section turns this argument into a proof that covers all processes with waves of very different lengths.

\subsection{Vertex without denominators}

Let $K_1=\sum_{i\in\mathrm{in}}k_i$ and $D=k_4k_5k_6-k_1k_2k_3$ as in Sec.~\ref{sec:LIA}. We write
\begin{equation}
V^{(1)}=\frac{P_6}{D}\,\mathcal H .
\label{eq:S_Hdef}
\end{equation}
By Eq.~(\ref{eq:S_factor}) and the relation $(k_r-k_i)(k_r-k_j)(k_r-k_l)=D$, all denominators $\Omega^{(0)}$ are equal to $-2D/(k_r-k_i)$. Let $\tau_1,\tau_2$ be the ratios $A^{(1)}/P_4$ for the two four-wave amplitudes in a term of $Q$, and let $h$ be the average of $\Omega^{(1)}/\Omega^{(0)}$ over the two forms of the denominator. Equations~(\ref{eq:S_four})--(\ref{eq:S_S}) then give
\begin{equation}
\mathcal H=D\,\frac{B^{(1)}}{P_6}+\frac{K_1}{4}\left[\sum_{i\in\mathrm{in}}\omega_i^{(1)}-\sum_{r\in\mathrm{out}}\omega_r^{(1)}\right]+\frac12\sum_{i\in\mathrm{in},\;r\in\mathrm{out}}(k_r-k_i)\,p^2\,(\tau_1+\tau_2+h),\qquad p=K_1-k_i-k_r .
\label{eq:S_Hnum}
\end{equation}
The second term is $S$. To obtain it, one uses the two relations that follow at common $K_1$ from the expansion of the products,
\begin{equation}
\sum_{i,r}(k_r-k_i)p^2=9D-\tfrac12K_1\Bigl(\sum_{r\in\mathrm{out}}k_r^2-\sum_{i\in\mathrm{in}}k_i^2\Bigr),\qquad
\sum_{i,r}(k_r^2-k_i^2)p^2=0,
\end{equation}
where the second one holds on the LIA manifold. The function $\mathcal H$ is homogeneous of degree three and changes sign when the incoming and outgoing triples are interchanged. Unlike $V^{(1)}$, it contains no denominators. We have verified that Eqs.~(\ref{eq:S_Hdef}) and~(\ref{eq:S_Hnum}) agree with Eq.~(\ref{eq:S_four}) to 12 digits.

\subsection{Vertex for four long waves}

For the collision $q_1,q_2,k_3\to q_4,q_5,k_6$ with $q_{1,2,4,5}\sim q\ll k_{3,6}$, the vertex can be found in a closed form, which we use to justify the estimate~(\ref{eq:S_curv}). Let $k_3>0$ and $\delta=k_6-k_3$. We denote $P_4=q_1q_2q_4q_5$ and $\Delta_0=q_1^2+q_2^2-q_4^2-q_5^2$. The conservation laws give
\begin{equation}
2k_3\delta=\Delta_0,\qquad D=\tfrac12k_3\Delta_0,\qquad P_6=k_3^2P_4
\label{eq:S_kin4}
\end{equation}
up to relative corrections of order $q/k_3$. For the four long waves alone, the sum of the wave numbers is conserved to this accuracy, whereas the sum of their squares is not. We define for them
\begin{equation}
\tau_L=\frac{A^{(1)}(q_1,q_2\to q_4,q_5)}{P_4},\qquad
h_L=\frac{\omega^{(1)}_{q_1}+\omega^{(1)}_{q_2}-\omega^{(1)}_{q_4}-\omega^{(1)}_{q_5}}{\Delta_0}.
\end{equation}

We evaluate Eq.~(\ref{eq:S_Hnum}) to order $q^2$, omitting terms of order $q^3\varrho(q/k_3)$, where $\varrho(x)=1+|\ln x|$. We set $\ell=1$ in Eq.~(\ref{eq:S_step1}) and use the following limits, obtained from Eq.~(\ref{eq:S_FP}) at $q\to0$:
\begin{align}
&\frac{A^{(1)}}{P_4}\to\tau_f=\ln k_3-\tfrac12\quad\text{for }(q_2,k_3\to q_4,p),\qquad
\frac{A^{(1)}}{P_4}\to\ln k_3-1\quad\text{for }(q_1,q_2\to k_6,p),\nonumber\\
&\frac{B^{(1)}}{P_6}\to\tfrac32-\tfrac92\ln k_3,\qquad
\lambda\equiv\frac1{2k_3}\left.\frac{d\omega^{(1)}_k}{dk}\right|_{k=k_3}=\tfrac12-\ln k_3 .
\label{eq:S_limits4}
\end{align}
In the first line, $P_4$ stands for the product of the four wave numbers of the respective process. The contributions to $\mathcal H$ are as follows.
\begin{enumerate}
\item The first term in Eq.~(\ref{eq:S_Hnum}) gives $D\left(\frac32-\frac92\ln k_3\right)$, and the second term gives $\frac12D(h_L-\lambda)$.
\item $k_i=k_3$, $k_r=k_6$. Here $p\approx-k_3$, both amplitudes are given by the second limit in Eq.~(\ref{eq:S_limits4}), and $h=1-\ln k_3$. Since $\delta k_3^2=D$, the contribution is $\frac12D(\ln k_3-1)$.
\item One of $k_i$, $k_r$ is short and the other is long. The virtual wave is then also long. For example, if $k_i=k_3$ and $k_r=q_4$, then $p=q_5+\delta$. One of the two amplitudes involves only long waves and gives $\tau_L$, and the other one gives $\tau_f$. The two forms of the denominator give $h=\frac12(h_L+\lambda)$. The sum of $\frac12(k_r-k_i)p^2$ over the four terms of this type is $\frac12k_3\Delta_0=D$, so that the contribution is $D\left[\tau_L+\tau_f+\frac12(h_L+\lambda)\right]$.
\item Both $k_i$ and $k_r$ are long. Consider the pair of terms $(k_i,k_r)=(q_1,q_4)$ and $(q_2,q_5)$. With $u=q_2-q_4$, the virtual waves are $p=k_3+u$ and $p=k_3-u$, respectively. Both terms contain the same long-wave transitions, $q_2\to q_4$ and $q_1\to q_5$, and differ only in the order in which they occur and, hence, in the wave number of the short wave. The corrections of order $q\varrho(q/k_3)$ to $\tau_1+\tau_2+h$, which depend on the long waves, are therefore the same. Since $q_5-q_2=-(q_4-q_1)-\delta$, they cancel in the sum of the two terms. With $g(k_3)=2\tau_f+\lambda=\ln k_3-\frac12$, what remains is
\begin{equation}
\tfrac12(q_4-q_1)\,u\,\bigl(4k_3g+k_3^2g'\bigr)-\tfrac12\delta k_3^2g
=\tfrac12D\bigl(3g+k_3g'\bigr),
\end{equation}
where we have used $(q_4-q_1)u=\Delta_0/2=D/k_3$. The other pair, $(q_1,q_5)$ and $(q_2,q_4)$, gives the same. The total is $D(3g+k_3g')=D\left(3\ln k_3-\frac12\right)$.
\end{enumerate}
In the sum, the terms with $\ln k_3$ and the constants cancel, and $h_L$ enters with the coefficient one. The result is
\begin{equation}
V=P_6\,(\tau_L+h_L)\left[1+\dots\right],
\label{eq:S_VL}
\end{equation}
where the omitted terms add to $\tau_L+h_L$ a correction of order $(q/k_3)\,\varrho(q/k_3)$. The vertex thus depends on the short wave only through the factor $k_3^2$ in $P_6$. We have verified Eq.~(\ref{eq:S_VL}) numerically for ten random sets of long waves with $q/k_3\sim10^{-9}$, where the two sides agree within the expected accuracy, and the contributions 1--4 separately for one set.

The expression $\tau_L+h_L$ is a function of the ratios of the long wave numbers only: a common factor in all $q_j$ changes $\tau_L$ and $h_L$ by opposite logarithms. For comparable long waves, it is of order one, and $V$ is of the order of the product of all the wave numbers. When one of the $q_j$ becomes much smaller than the others, $V=o(q_j)$ by the rotational symmetry (Sec.~\ref{sec:symmetry}), so that $\tau_L+h_L$ vanishes. The numerical evaluation shows that it vanishes linearly, i.e., $V\propto q_j^2$. This justifies Eq.~(\ref{eq:S_curv}).

\textit{Contribution to the collision integral.}---In the kinetic equation, the probability of a collision is proportional to $V^2$, which for comparable long waves is of the order of $P_6^2$. Such collisions, however, affect the short kelvon only through the small change of its wave number. This is seen from the symmetrized form of the collision integral, Eq.~(\ref{eq:S_weak}) below. For a function $\varphi$ that vanishes at the long waves, the contribution of the collisions $q_1,q_2,k_3\to q_4,q_5,k_6$ contains the product
\begin{equation}
V^2\,(n_{k_6}-n_{k_3})\,[\varphi(k_3)-\varphi(k_6)]\approx-V^2(k_6-k_3)^2\,\frac{dn_k}{dk}\,\frac{d\varphi}{dk}\bigg|_{k=k_3},
\end{equation}
multiplied by $n_{q_1}n_{q_2}n_{q_4}n_{q_5}$. The terms linear in $k_6-k_3$, which diverge, are absent. As discussed above, they cancel because the exchange of the long waves reverses the sign of the change of $k_3$. What remains is a slow diffusion of the short kelvons in the wave-number space, with a coefficient determined by $V^2(k_6-k_3)^2$. By Eq.~(\ref{eq:S_curv}), it is estimated as $(k_3q_1^2q_2^2q_4^2q_5^2/q^2)^2$. Collisions with long waves of order $q$ contribute $\propto q^{3+12-4\beta}=q^{7/5}$, which vanishes at $q\to0$.

\subsection{Symmetrization}

The integrand of Eq.~(\ref{eq:S_St}) without $n$ is symmetric under permutations within the triples and under the interchange of the incoming and outgoing triples, while the bracket changes sign under the interchange. For any smooth function $\varphi$, we therefore have
\begin{equation}
\int dk\,\varphi(k)\,\mathrm{St}_k=\frac c6\int d\mu\,V^2\prod_jn_{k_j}\,D_{1/n}D_\varphi .
\label{eq:S_weak}
\end{equation}
For $n_k=|k|^{-\beta}$, Eq.~(\ref{eq:S_Hdef}) gives
\begin{equation}
V^2\prod_jn_{k_j}\,D_{1/n}D_\varphi=\mathcal H^2\prod_j|k_j|^{2-\beta}\;\frac{D_{1/n}}{D}\,\frac{D_\varphi}{D}.
\label{eq:S_sym}
\end{equation}
The key point is that the last two factors are bounded. Indeed, the incoming and the outgoing wave numbers are the roots of two cubic polynomials that differ only by the constant $D$. If $r_1,r_2,r_3$ are the roots of the polynomial $x^3-s_1x^2+s_2x-s_3$, then, at fixed $s_1$ and $s_2$,
\begin{equation}
\frac{d}{ds_3}\sum_{j=1}^3\varphi(r_j)=\sum_{j=1}^3\frac{\varphi'(r_j)}{\prod_{l\ne j}(r_j-r_l)}=[r_1,r_2,r_3]\varphi' ,
\label{eq:S_dd}
\end{equation}
where $[r_1,r_2,r_3]\varphi'$ is the second divided difference of $\varphi'$, whose magnitude does not exceed $\frac12\max|\varphi'''|$. The values of $s_3$ with three real roots form an interval. Integrating Eq.~(\ref{eq:S_dd}) from one triple to the other, we obtain $|D_\varphi/D|\le\frac12\max|\varphi'''|$. For $\varphi=1/n=|k|^{17/5}$, the third derivative is proportional to $|k|^{2/5}$ and is bounded at $K\sim1$. The symmetrized integrand thus contains neither the poles of $V$ nor the leading terms~(\ref{eq:S_four_long}).

\subsection{Bounds on $\mathcal H$}

By homogeneity, it is sufficient to consider $1\le K\le2$. Let $\varrho(x)=1+|\ln x|$. We show that
\begin{equation}
|\mathcal H|\le c'm\,\varrho(m),
\label{eq:S_bound1}
\end{equation}
and that, for the collisions $q_1,q_2,k_3\to q_4,q_5,k_6$ with four long waves, where $q=\max_j|q_j|\ll k_{3,6}$,
\begin{equation}
|\mathcal H|\le c'q^2\varrho(q).
\label{eq:S_bound2}
\end{equation}

\textit{Continuity.}---The vertices follow from Eq.~(\ref{eq:S_expansion}) of Sec.~\ref{sec:Hinv}. Each factor $w_1-w_2$ in Eq.~(\ref{eq:S_expansion}) gives $e^{ikx}-1=ikx\int_0^1dt\,e^{itkx}$. The ratios $A^{(1)}/P_4$ and $B^{(1)}/P_6$ are therefore, up to constants, combinations of averages of $\ln|L_0+\sum_jt_jL_j|$ over $0\le t_j\le1$, where $L_j$ are the wave numbers of the factors $w_1-w_2$ and $L_0$ comes from the factors $w'$. Let the largest wave number in the vertex be of order one. If at least one of the $L_j$ is of order one, the integration over the corresponding $t_j$ smooths the logarithm. If all of them are small, the two waves that enter through $w'$ are of order one by momentum conservation, and the argument of the logarithm does not vanish. In both cases, a change of the wave numbers by $\delta$ changes the average by no more than $c'\delta\varrho(\delta)$. The same is true of $h$, which is an average of the second derivative of $\omega^{(1)}$, i.e., again of a logarithm. If all wave numbers in a four-wave vertex are of order $R\ll1$, then $\tau$ and $h$ grow as $\varrho(R)$, but they enter Eq.~(\ref{eq:S_Hnum}) with the factor $p^2\lesssim R^2$. Consequently,
\begin{equation}
|\mathcal H(\{k\})-\mathcal H(\{k'\})|\le c'\delta\varrho(\delta),\qquad\delta=\max_j|k_j-k'_j| .
\label{eq:S_loglip}
\end{equation}

\textit{One long wave.}---When one wave number is zero and the others are not, $D\ne0$ and $V^{(1)}/P_6=0$ by Secs.~\ref{sec:symmetry} and~\ref{sec:direct}, so that $\mathcal H=0$. This is the only step that relies on the rotational symmetry. If more than one wave number is zero, either the two triples coincide, and $\mathcal H=0$ by antisymmetry, or the configuration is a limit of those with a single zero, and $\mathcal H=0$ by continuity. Let now the smallest wave number be $m\ll1$. We set it to zero and restore the conservation of $\sum k$ and $\sum k^2$ by changing two other wave numbers. One can always choose two that differ by an amount of order one, because five waves with nearly equal wave numbers cannot satisfy the conservation of $\sum k$. The required changes are then of order $m$, and Eq.~(\ref{eq:S_bound1}) follows from Eq.~(\ref{eq:S_loglip}).

\textit{Four long waves.}---In this case, $k_6-k_3\sim q^2$ and $D\sim q^2$, so that the first two terms in Eq.~(\ref{eq:S_Hnum}) are of order $q^2\varrho(q)$. In the sum over $i$ and $r$, there are three types of terms. If both $k_i$ and $k_r$ belong to the short waves, then $k_r-k_i\sim q^2$. If only one of them does, then $p\sim q$ and $p^2\varrho(q)\sim q^2\varrho(q)$. If both belong to the long waves, then $p$ is of order one, and $\tau_1+\tau_2+h$ differs from a common limit by $\mathcal O(q\varrho(q))$. The deviations contribute $\mathcal O(q^2\varrho(q))$, since $k_r-k_i\sim q$. The common limit is multiplied by $\sum(k_r-k_i)p^2$ over the long waves, which is $\mathcal O(q^2)$, because the sums of the long wave numbers in the two triples differ only by $k_3-k_6\sim q^2$ and $p^2$ is constant up to $\mathcal O(q)$. This proves Eq.~(\ref{eq:S_bound2}).

We have tested both bounds numerically on random resonant sets of wave numbers. With $m$ and $q$ down to $10^{-5}$, the ratios $|\mathcal H|/[m\varrho(m)]$ and $|\mathcal H|/[q^2\varrho(q)]$ do not exceed $0.14$ and $0.05$, respectively, and show no growth at small $m$ and $q$.

\subsection{Convergence}

We now show that
\begin{equation}
\mathcal I=\int_{1\le K\le2}d\mu\;\mathcal H^2\prod_{j=1}^6|k_j|^{-7/5}<\infty .
\label{eq:S_I}
\end{equation}
Let the magnitudes of the wave numbers be of order $r_1,\dots,r_6$. We estimate the contribution of such processes and then sum over $r_j=2^{-n_j}$. The two delta functions eliminate two wave numbers $k_a$ and $k_b$ with the Jacobian $1/(2|k_a-k_b|)$. The conservation laws require at least two waves with $|k|\sim1$, which we call short. There are three cases.
\begin{enumerate}
\item \textit{Two short waves differ by an amount of order one.} We eliminate these two. The phase space is then of order $\prod_jr_j$, and Eq.~(\ref{eq:S_bound1}) gives a contribution of order $m^2\varrho^2(m)\prod_jr_j^{-2/5}\le m^{2/5}\varrho^2(m)$, since no more than four waves are long.
\item \textit{Four short waves with nearly equal wave numbers and two long waves, $m\le q$.} Here $q$ and $m$ are the magnitudes of the two long waves. We eliminate one short wave and the wave $q$. The phase space is of order $m$, and the contribution is of order $m\,(mq)^{-7/5}m^2\varrho^2(m)\le m^{1/5}\varrho^2(m)$.
\item \textit{Two short waves with nearly equal wave numbers and four long waves, $q_1,q_2,k_3\to q_4,q_5,k_6$.} At least two of the latter are of order $q$, because the sums of the long wave numbers in the two triples differ only by $\mathcal O(q^2)$. Eliminating one short wave and one of these two, we find a contribution of order $q^{-9/5}m^{-4/5}\min[m^2\varrho^2(m),q^4\varrho^2(q)]\le(mq)^{1/5}\varrho^2(m)$, where we have used $\min(X,Y)\le\sqrt{XY}$.
\end{enumerate}
If all six waves are short, the integral converges, because the Jacobian singularity is integrable. The number of combinations of $r_j$ at a given $m$ grows only as a power of $\varrho(m)$, so that the sum converges. This proves Eq.~(\ref{eq:S_I}) and shows that the contribution of $m/K<\epsilon$ to $\mathcal I$ vanishes at $\epsilon\to0$.

A Monte Carlo evaluation illustrates this. The contributions of successive intervals of $m/K$ to $\mathcal I$ (in arbitrary units) are
\begin{center}
\setlength{\tabcolsep}{8pt}\renewcommand{\arraystretch}{1.25}\begin{tabular}{lcccc}
\hline\hline
$m/K$ & $10^{-2}$--$10^{-1}$ & $10^{-3}$--$10^{-2}$ & $10^{-4}$--$10^{-3}$ & $10^{-5}$--$10^{-4}$\\
\hline
Soft core, $H_a$ & $2.6(4)$ & $0.29(4)$ & $0.018(5)$ & $0.00065(5)$\\
Axial cutoff & $6.5(9)\times10^3$ & $1.0(5)\times10^5$ & $2.9(4)\times10^5$ & $1.6(2)\times10^6$\\
\hline\hline
\end{tabular}
\end{center}
For $H_a$, the contributions decrease rapidly with $m/K$. For the axial cutoff, they grow, and the integral diverges even after the symmetrization.

\subsection{Collision integral at a fixed wave number}

It remains to relate $\mathcal I$ to $\mathrm{St}_k$. We choose $\varphi$ in Eq.~(\ref{eq:S_weak}) to be a delta function at a given $k>0$ and write the six wave numbers as $\lambda u_j$ with $1\le\max_j|u_j|\le2$. In each term of $D_\varphi$, the delta function fixes $\lambda=k/|u_j|$. The powers of $\lambda$ add up to $14-5\beta=-3$, which gives
\begin{equation}
\mathrm{St}_k=\frac{c'}{k^3}\int_{1\le\max|u_j|\le2}d\mu(u)\;\mathcal H^2\prod_j|u_j|^{-7/5}\,\frac{D_\psi}{D},\qquad
\psi(u)=u^2Z\!\left(\frac{k}{|u|}\right).
\label{eq:S_Stk}
\end{equation}
Here $Z(\lambda)$ depends on the shape $\{u_j\}$ of the process and is the product of three factors: the ratio $D_{g}/D$ with $g(u)=\lambda^{-\beta}/n_{\lambda u}$, the product of the six ratios of $n_{\lambda u_j}$ to $|\lambda u_j|^{-\beta}$, and the cutoff function at $k_+$.

\textit{Uniform bound.}---For the spectrum $n_k\propto(k^2+k_-^2)^{-\beta/2}$, and generally if
\begin{equation}
n_k\le c'|k|^{-\beta},\qquad |(k\partial_k)^jn_k|\le c'n_k,\qquad
\left|\partial_k^3(k\partial_k)^j\frac1{n_k}\right|\le c'|k|^{\beta-3}\qquad(j\le3)
\label{eq:S_class}
\end{equation}
with $c'$ independent of $k_-$, the function $Z$ and its derivatives $(\lambda\partial_\lambda)^jZ$ with $j\le3$ are bounded uniformly in $k_-$, $k_+$, and the shape. For the first factor in $Z$, this follows from Eq.~(\ref{eq:S_dd}). Therefore, $|\psi''|\le c'$ and $|\psi'''|\le c'/|u|$. If the three roots in Eq.~(\ref{eq:S_dd}) span an interval of order one, the divided difference of $\psi'$ is bounded by $\max|\psi''|$ divided by this span. If the span is small, all three roots are of order one, and the bound on $\psi'''$ applies. In both cases, $|D_\psi/D|\le c'$, and the integrand of Eq.~(\ref{eq:S_Stk}) does not exceed that of $\mathcal I$ times a constant.

\textit{Proof of the result.}---(1) At $k_->0$, the occupation numbers are bounded, $V$ vanishes when any of the wave numbers does, and the range of integration is finite. The poles of $V$ at $D=0$ are harmless: at a distance $\delta$ from a trivial process, $|\mathcal H|\le c'\delta\varrho(\delta)$, whereas the bracket in Eq.~(\ref{eq:S_St}) is proportional to $D$ and $|D|$ is not smaller than of order $\delta^2$, so that the integrand grows at most logarithmically. The exception is six nearly equal wave numbers, within an interval $s\ll1$. There, $|D|$ can be as small as of order $s\delta^2$, but the integrand is at most of order $\varrho^2(\delta)/s$ and the phase space is proportional to $s^2$, so that the contribution is finite. (2) If $m/K<\epsilon$ is excluded from Eq.~(\ref{eq:S_Stk}), the error is bounded by the corresponding part of $\mathcal I$, which vanishes at $\epsilon\to0$. Two spectra that coincide at $|q|\ge\epsilon k$ differ only in such processes, because the largest wave number in each process is at least $k$. (3) At $k_-\to0$ and $k_+\to\infty$, the ratio $Z$ tends to $D_{1/n}/D$ for $n=|u|^{-\beta}$, which does not depend on $\lambda$. Hence, $\psi\propto u^2$ and $D_\psi=0$ by the conservation of $\sum k^2$. Since the integrand is bounded by an integrable function, the limit and the integration can be interchanged, and $\mathrm{St}_k\to0$. $\blacksquare$

\textit{Scope.}---The proof applies to the leading order in $1/\ln(1/ak)$ and to wavelengths much larger than $a$, which are the conditions of the kinetic theory itself. At the upper end of the spectrum, it assumes a cutoff that treats all six waves equally. Spectra that fall off much faster than $|k|^{-17/5}$ at large $k$, e.g., because of strong dissipation, do not satisfy Eq.~(\ref{eq:S_class}) and are not covered. The long-wavelength end, which has been the subject of the controversy, is treated without such an assumption.

\section{Violation of the conservation of $L_\perp$ by the axial cutoff}
\label{sec:Lperp}

This section derives Eq.~\mainTorque\ of the main text and the unique local correction that restores the conservation of $L_\perp$.

\textit{Boundary conditions.}---We consider a distortion that vanishes outside a finite interval, so that $\int w'dz=0$. This condition is essential, because $\int zw\,dz$ is not defined on a periodic line, and a periodic cell with a fixed axial length is itself not invariant under a tilt. The divergence of the energy at large distances can be removed without breaking the rotational symmetry by multiplying the integrand of $H$ by a smooth function of the distance $|\bm r_1-\bm r_2|$ in space, which equals one up to a large distance and vanishes beyond twice that distance. The ends of the line are placed on its straight part, farther from the distortion than this range, and are moved together with the line. Since $w=0$ there, the axial positions of the ends do not change to first order in the variations considered below, and the ends do not contribute to the change of the energy.

\textit{Poisson bracket with $L_\perp$.}---For the equation of motion $i\dot w=\delta H/\delta w^*$, the rate of change of any functional $F$ is $\dot F=\{F,H\}$, where
\begin{equation}
\{F,G\}=-i\int dz\left[\frac{\delta F}{\delta w}\frac{\delta G}{\delta w^*}-\frac{\delta F}{\delta w^*}\frac{\delta G}{\delta w}\right].
\label{eq:S_bracket}
\end{equation}
From Eq.~\mainLperp\ of the main text, we find $\delta L_\perp/\delta w=2z+ww^{*\prime}$ and $\delta L_\perp/\delta w^*=-ww'$, so that
\begin{equation}
\dot L_\perp=\{L_\perp,H\}=-i\int dz\left[(2z+ww^{*\prime})\frac{\delta H}{\delta w^*}+ww'\frac{\delta H}{\delta w}\right].
\label{eq:S_LH}
\end{equation}
The integral is the first-order change $\delta H$ of the Hamiltonian under the variation
\begin{equation}
\delta w=ww',\qquad \delta w^*=2z+ww^{*\prime},
\label{eq:S_var}
\end{equation}
in which $w$ and $w^*$ are varied independently. Hence $\{L_\perp,H\}=-i\,\delta H$, and it remains to find $\delta H$ for each of the three Hamiltonians.

The variation~(\ref{eq:S_var}) has a simple geometric meaning. It moves each point of the line according to
\begin{equation}
z\to z-w,\qquad w\to w,\qquad w^*\to w^*+2z,
\label{eq:S_move}
\end{equation}
to first order in the displacement. The terms $ww'$ and $ww^{*\prime}$ appear in Eq.~(\ref{eq:S_var}) because the fields are compared at fixed $z$. This is a rotation with complex coefficients: it preserves the form $dz^2+dw\,dw^*$ and, therefore, all distances $|\bm r_1-\bm r_2|$, scalar products $d\bm r_1\cdot d\bm r_2$, and arc lengths.

\textit{Original Hamiltonian $H_a^{\orig}$.}---Let
\begin{equation}
K(z_1,z_2)=\frac{1+\re(w_1'^*w_2')}{\sqrt{(z_1-z_2)^2+|w_1-w_2|^2}}
\label{eq:S_K}
\end{equation}
be the integrand of Eq.~\mainHsharp\ of the main text. The product $K\,dz_1dz_2=d\bm r_1\cdot d\bm r_2/|\bm r_1-\bm r_2|$ does not change when the two points move according to Eq.~(\ref{eq:S_move}). At fixed $z_1$ and $z_2$, the integrand therefore changes by a total derivative,
\begin{equation}
\delta K=\frac{\partial}{\partial z_1}(w_1K)+\frac{\partial}{\partial z_2}(w_2K).
\label{eq:S_dK}
\end{equation}
We integrate it over the domain $\mathcal{C}_{\orig}$, i.e., $|z_1-z_2|>a$. Since $w=0$ at the ends of the line, only the boundary $|z_1-z_2|=a$ contributes. Its two parts, $z_2=z_1+a$ and $z_1=z_2+a$, give equal contributions, so that
\begin{equation}
\delta H_a^{\orig}=-2\int dz\,[w(z+a)-w(z)]\,K(z,z+a).
\end{equation}
The Poisson bracket is therefore
\begin{equation}
\dot L_\perp=\{L_\perp,H_a^{\orig}\}=2i\int dz\,[w(z+a)-w(z)]\,
\frac{1+\re[w'^*(z)w'(z+a)]}{\sqrt{a^2+|w(z+a)-w(z)|^2}} .
\label{eq:S_exact}
\end{equation}
This is the first line of Eq.~\mainTorque\ of the main text. It is exact for any $a$ and any amplitude.

\textit{Limit $a\to0$.}---For a smooth line, $w(z+a)-w(z)\to aw'$, while the square root tends to $a\sqrt{1+|w'|^2}$. The powers of $a$ cancel and
\begin{equation}
\dot L_\perp\to2i\int dz\,w'\sqrt{1+|w'|^2}
=i\int dz\left[|w'|^2w'-\frac14|w'|^4w'+\dots\right],
\label{eq:S_torque}
\end{equation}
which gives the second and third lines of Eq.~\mainTorque. The term linear in $w'$ vanishes because $\int w'dz=0$. The rest does not vanish in general. For example, let $g(z)\ge0$ be a smooth bump and consider the planar profile $w'=\epsilon[g(z)-\frac12g((z-d)/2)]$, with $d$ so large that the two parts do not overlap. Then $\int w'dz=0$, but
\begin{equation}
\int dz\,w'\sqrt{1+|w'|^2}=\epsilon\int dz\,g\left[\sqrt{1+\epsilon^2g^2}-\sqrt{1+\epsilon^2g^2/4}\,\right],
\end{equation}
which is strictly positive for $\epsilon>0$.

The meaning of Eq.~(\ref{eq:S_torque}) is simple. Per unit length, the axial cutoff changes the energy of a straight line tilted by an angle $\theta$ by $-\ln(1+\tan^2\theta)=2\ln\cos\theta$. The energy thus depends on the direction of the line, and the corresponding torque per unit length is $2\tan\theta=2|w'|$. Equation~(\ref{eq:S_torque}) sums these torques along the line, with $\sqrt{1+|w'|^2}\,dz$ being the element of length.

\textit{Arc-length cutoff, $H_a^{\arc}$.}---The integrand is the same, but the pairs are now selected by their arc-length separation. We include the cutoff condition in the integrand through the step function $\Theta=\theta(|\xi_1-\xi_2|-a)$, where $\xi_j=\xi(z_j)$. Unlike in $H_a^{\orig}$, the domain depends on the shape of the line and must be varied together with $K$. Under the variation~(\ref{eq:S_var}), the element of length changes by $\delta\xi'=(w\xi')'$, so that
\begin{equation}
\delta(\xi_1-\xi_2)=w_1\xi_1'-w_2\xi_2'
=\left(w_1\frac{\partial}{\partial z_1}+w_2\frac{\partial}{\partial z_2}\right)(\xi_1-\xi_2).
\label{eq:S_dxi}
\end{equation}
The step function, which depends only on $\xi_1-\xi_2$, changes in the same way. Combining this with Eq.~(\ref{eq:S_dK}), we obtain
\begin{equation}
\delta(K\Theta)=\frac{\partial}{\partial z_1}(w_1K\Theta)+\frac{\partial}{\partial z_2}(w_2K\Theta).
\end{equation}
The integral now extends over all $z_1$ and $z_2$, and it vanishes because $w=0$ at the ends of the line:
\begin{equation}
\{L_\perp,H_a^{\arc}\}=-i\,\delta H_a^{\arc}=0.
\label{eq:S_arc_zero}
\end{equation}
In other words, the boundary $|\xi_1-\xi_2|=a$ moves together with the points of the line, and no pair crosses it. In $H_a^{\orig}$, the boundary $|z_1-z_2|=a$ stays fixed while the points move across it. Equation~(\ref{eq:S_arc_zero}) refers to the energy in which $\xi$ is understood as a functional of $w$. When this dependence is made explicit by expanding in powers of $a$, as described below, the bracket vanishes in each order separately, because the variation~(\ref{eq:S_var}) does not depend on $a$.

\textit{Soft core, $H_a$.}---Here there is no boundary at short distances. The integrand,
\begin{equation}
K_a(z_1,z_2)=\frac{1+\re(w_1'^*w_2')}{\sqrt{(z_1-z_2)^2+|w_1-w_2|^2+a^2}},
\end{equation}
depends on the same invariants $d\bm r_1\cdot d\bm r_2$ and $|\bm r_1-\bm r_2|$ as $K$ and satisfies Eq.~(\ref{eq:S_dK}) as well. The integral over all $z_1$ and $z_2$ again vanishes, and
\begin{equation}
\{L_\perp,H_a\}=0 .
\label{eq:S_soft_zero}
\end{equation}
Since $H_a$ is already an explicit functional of $w$, the conservation of $L_\perp$ is exact at any $a$ without further steps.

\textit{Relation to tilts.}---The real and imaginary parts of $L_\perp$ generate real rotations. An infinitesimal tilt in an arbitrary direction is described by a complex parameter $\varepsilon$. It moves each point of the line by $\varepsilon z$ in the transverse plane and by $-X$ along the axis, where $X=\re(\varepsilon^*w)$. At fixed $z$, this gives
\begin{equation}
\delta w=\varepsilon z+Xw',
\label{eq:S_tilt_general}
\end{equation}
which is the sum of the variation~(\ref{eq:S_var}) multiplied by $\varepsilon^*/2$ and its complex conjugate. Equation~(\ref{eq:S_tilt}) is the case of real $\varepsilon=\theta$. The generator is $\im(\varepsilon^*L_\perp)$; in particular, $J=\im L_\perp$. For any Hamiltonian, the change of the energy under the tilt is
\begin{equation}
\delta H=-\im\bigl(\varepsilon^*\{L_\perp,H\}\bigr).
\label{eq:S_noether}
\end{equation}
The conservation of $L_\perp$ is thus equivalent to the invariance of the Hamiltonian under tilts in all directions.

\textit{Uniqueness of the local correction.}---For $H_f=\int f(u)\,dz$ with $u=|w'|^2$, integration by parts gives
\begin{equation}
\left.\dot L_\perp\right|_{H_f}=-i\int dz\,w'\,[2(1+u)f'(u)-f(u)] .
\label{eq:S_local}
\end{equation}
The expression in the square brackets vanishes for the length of the line, $f=\sqrt{1+u}$. Adding $H_f$ to $H_a^{\orig}$ restores the conservation of $L_\perp$ at $a\to0$ if
\begin{equation}
\int dz\,w'Y(|w'|^2)=0,\qquad Y(u)=2(1+u)f'(u)-f(u)-2\sqrt{1+u},
\end{equation}
for every localized distortion. This requires $Y$ to be constant. To see this, take a planar line that rises with slope $p$ over a length $\ell_p$ and descends with slope $-q$ over a length $\ell_q$, where $p\ell_p=q\ell_q$, and let these lengths be much larger than those of the smooth transitions. The condition becomes $Y(p^2)=Y(q^2)$ for arbitrary $p$ and $q$. This proves the condition on $f$ given in the main text, and its general solution is
\begin{equation}
f(u)=\sqrt{1+u}\,\ln(1+u)+c_1\sqrt{1+u}+c_0 .
\label{eq:S_unique}
\end{equation}
The first term is $\Delta H$. The correction is unique in the class of local functions of the slope, apart from an additive constant and a multiple of the length. Rotationally invariant functionals outside this class can always be added without affecting $L_\perp$. Rescaling $a$ in the axial cutoff changes only $c_1$ and cannot remove the violation.

\textit{Arc-length cutoff as a Hamiltonian.}---The bracket~(\ref{eq:S_arc_zero}) vanishes because the cutoff condition $|\xi(z_2)-\xi(z_1)|>a$ follows the shape of the line. To serve as a Hamiltonian, however, the energy with this condition must be written explicitly as a functional of the canonical variable $w$. For a smooth line this is done by expanding in powers of $ak_{\max}$, which turns the difference between the two cutoff conditions into a series of local counterterms,
\begin{equation}
H_a^{\arc}=H_a^{\orig}+\Delta H+a^2\Delta H^{(2)}+\mathcal{O}(a^4).
\label{eq:S_series}
\end{equation}
To find them, we integrate over the pairs that are excluded by only one of the two conditions. Let $\zeta$ be the arc-length separation of a pair and $\zeta_*$ its value at the axial separation $a$. With $g=\sqrt{1+|w'|^2}$ and the curvature of the line $\varkappa$, the difference is
\begin{equation}
\begin{gathered}
H_a^{\arc}-H_a^{\orig}=2\int dz\,g\int_a^{\zeta_*}d\zeta\left[\frac1\zeta-\frac{11}{24}\varkappa^2\zeta+\dots\right],\\
\zeta_*=ag+\frac{a^2}{2}g'+\frac{a^3}{6}g''+\dots,\qquad
\varkappa^2=\frac{|w''|^2-g'^2}{g^4}.
\end{gathered}
\end{equation}
The expression in the brackets is the integrand of the energy at small $\zeta$, in which the omitted terms contribute only beyond the order $a^2$. Odd powers of $a$ cancel, because the two points of a pair are interchangeable. The leading term is $\Delta H$, and after an integration by parts the next one is
\begin{equation}
\Delta H^{(2)}=-\int dz\left[\frac{g'^2}{4g}+\frac{11}{24}\,g\,|w'|^2\varkappa^2\right].
\label{eq:S_DH2}
\end{equation}
The conservation of $L_\perp$ holds order by order: each counterterm cancels the term of the same order in the expansion of Eq.~(\ref{eq:S_exact}) in powers of $a$. If the series is truncated after $\Delta H$, a violation of relative order $(ak_{\max})^2$ remains, which vanishes in the limit $a\to0$ considered in this work. The counterterm~(\ref{eq:S_DH2}) depends on $w''$ and therefore lies outside the class of functions of the slope considered above. The soft-core Hamiltonian requires no counterterms.

The correction to the relation $H_a=H_{a/2}^{\arc}$ of the main text, where the logarithmic factor in its estimate is omitted, is found in the same way. At small $\zeta$, the integrand of the soft-core energy per unit length is
\begin{equation}
\frac{1-\varkappa^2\zeta^2/2}{\sqrt{\zeta^2-\varkappa^2\zeta^4/12+a^2}} .
\end{equation}
At $\zeta\gg a$, its expansion in powers of $a$ contains, apart from terms independent of the curvature, the term $\frac{3}{16}\varkappa^2a^2/\zeta$. The integral of this term is logarithmic and extends from $\zeta\sim a$ to $\zeta\sim k_{\max}^{-1}$. For the sharp cutoff, the corrections come only from $\zeta\sim a$ and contain no logarithm. Taking into account both signs of $\zeta$, we obtain
\begin{equation}
H_a-H_{a/2}^{\arc}=\frac38\,a^2\ln\frac{1}{ak_{\max}}\int dz\,g\,\varkappa^2+\mathcal{O}\bigl((ak_{\max})^2\bigr),
\label{eq:S_soft_arc}
\end{equation}
where $g\,dz$ is the element of length. The correction depends only on the geometry of the line and does not violate the conservation of $L_\perp$.

\textit{Can a modified $L_\perp$ be conserved?}---The violation of the conservation of $L_\perp$ does not by itself exclude a conserved quantity of a slightly different form. Unlike Eqs.~(\ref{eq:S_exact})--(\ref{eq:S_unique}), the following answer relies on the leading order in $1/\Lambda$. We keep the local part of the axial-cutoff energy, $\int dz\,[2\Lambda\sqrt{1+u}-\sqrt{1+u}\,\ln(1+u)]$, and write its integrand as $h_1u+h_2u^2+h_3u^3+\dots$ up to a constant. As in Sec.~\ref{sec:result}, the nonlocal part, which is the same for all three regularizations, is expected to contribute only corrections of relative order $1/\Lambda$. For the modified quantity $L_\perp^{(\lambda)}=\int dz\,[2zw-\lambda|w|^2w']$, we obtain
\begin{equation}
\dot L_\perp^{(\lambda)}=-i\int dz\,w'\left[(4h_2+\lambda h_1)u+(6h_3+3\lambda h_2)u^2+\dots\right].
\end{equation}
The choice $\lambda=-4h_2/h_1=\Lambda/(\Lambda-1)$ removes the cubic violation. To this order, the model with the axial cutoff is still tilt invariant, but in terms of the rescaled field $\sqrt\lambda\,w$. In the fifth order there is no freedom left, and to leading order in $1/\Lambda$
\begin{equation}
\dot L_\perp^{(\lambda)}=\frac{i}{2}\int dz\,|w'|^4w' .
\label{eq:S_fifth}
\end{equation}
This is the effect of the energy $-\frac{1}{12}\int|w'|^6dz$, by which the axial model differs, up to the sixth order, from the length of the line expressed in terms of $\sqrt\lambda\,w$. Adding fifth-order terms with regular coefficients to $L_\perp^{(\lambda)}$ cannot compensate Eq.~(\ref{eq:S_fifth}). They contribute to the time derivative in proportion to the frequency mismatch of the five waves, which vanishes on resonance, whereas Eq.~(\ref{eq:S_fifth}) is proportional to the product of the five wave numbers and does not vanish there.

This remainder is directly related to the scattering amplitude. The effective six-wave amplitude of the length is zero (Sec.~\ref{sec:LIA}), also after the field is rescaled. The amplitude is therefore given by the remaining energy alone. With $c_3=-1/12$, Eq.~(\ref{eq:S_rules}) yields
\begin{equation}
\Weff_a^{\orig}\to36c_3P_6=-3P_6 ,
\end{equation}
in agreement with Eq.~(\ref{eq:S_LLNR}). The part of the violation of $L_\perp$ that cannot be removed by a redefinition is thus exactly the linear term of Ref.~\cite{Laurie2010}.

\section{Rotationally invariant Hamiltonian up to the sixth order}
\label{sec:Hinv}

This section derives Eq.~\mainHinv\ of the main text and shows how the rotational symmetry works order by order.

\textit{Expansion.}---We write the soft-core Hamiltonian $H_a$ in terms of $s=z_2-z_1$, $\eta=\re(w_1'^*w_2')$, and
\begin{equation}
\alpha=\frac{|w_2-w_1|}{\sqrt{s^2+a^2}},
\end{equation}
as in the main text. The denominator of $H_a$ is $\sqrt{s^2+a^2}\sqrt{1+\alpha^2}$, and the integrand becomes
\begin{equation}
\frac{1+\eta}{\sqrt{s^2+a^2}\sqrt{1+\alpha^2}}=\frac1{\sqrt{s^2+a^2}}\left[1+\frac{2\eta-\alpha^2}2+\frac{3\alpha^4-4\alpha^2\eta}8+\frac{6\alpha^4\eta-5\alpha^6}{16}+\dots\right].
\label{eq:S_expansion}
\end{equation}
The first term is the energy of a straight line. The next three terms are of the second, fourth, and sixth order in $w'$ and give $H_0$, $H_1$, and $H_2$ in Eq.~\mainHinv\ of the main text. The expansion is valid at any $a$.

\textit{Relation to the original SHM.}---References~\cite{KozikSvistunov2004,KozikSvistunov2009} define the expansion parameter without the core size,
\begin{equation}
\alpha_0=\frac{|w_2-w_1|}{|s|},\qquad \alpha^2=\frac{s^2}{s^2+a^2}\,\alpha_0^2 .
\end{equation}
The two definitions differ only at $|s|\sim a$. There, both $\eta$ and $\alpha_0^2$ tend to $u=|w'|^2$, so that replacing $\alpha$ by $\alpha_0$ in Eq.~(\ref{eq:S_expansion}) changes the energy by local terms. They are determined by the integrals
\begin{equation}
J_n=\int_{-\infty}^{\infty}\frac{ds}{\sqrt{s^2+a^2}}\left[\left(\frac{s^2}{s^2+a^2}\right)^{\!n}-1\right],\qquad
J_1=-2,\quad J_2=-\frac83,\quad J_3=-\frac{46}{15}.
\end{equation}
In the three orders, the terms lost in the replacement are
\begin{equation}
-\frac{J_1}{2}\,u=u,\qquad
\left(\frac{3J_2}{8}-\frac{J_1}{2}\right)u^2=0,\qquad
\left(\frac{3J_2}{8}-\frac{5J_3}{16}\right)u^3=-\frac{1}{24}\,u^3 .
\end{equation}
Integrated over $z$, they coincide with the expansion~(\ref{eq:S_DH}) of $\Delta H$. After the replacement, the double integrals depend on the core only through the factor $1/\sqrt{s^2+a^2}$, which is equivalent to $1/|s|$ with the cutoff $|s|>a/2$, because both give $2\ln(2\ell/a)$ when integrated over $|s|<\ell$. They then become Eqs.~(31), (44), and~(45) of Ref.~\cite{KozikSvistunov2009}, divided by $\kappa/(4\pi)$, with $a_*=a/2$. The original SHM with this cutoff thus differs from $H_a$ by the absence of $\Delta H$, in agreement with Eq.~(\ref{eq:S_matching}). The remaining corrections are $\mathcal{O}\bigl((ak_{\max})^2\ln(1/ak_{\max})\bigr)$.

\textit{Rotational symmetry.}---The tilt~(\ref{eq:S_tilt_general}) consists of two parts, $\delta_1w=\varepsilon z$ and $\delta_3w=Xw'$. The first one lowers the order in $w$ by one, and the second one raises it by one. The invariance of the full Hamiltonian under the tilt therefore relates the neighboring orders,
\begin{equation}
\delta_1H_1+\delta_3H_0=0,\qquad
\delta_1H_2+\delta_3H_1=0,
\label{eq:S_orders}
\end{equation}
while $\delta_1H_0=0$ because the distortion is localized. These relations are exact at any $a$. In the original SHM, both of them are violated, because the contributions of $\Delta H$ to $H_0$ and $H_2$ are missing. Equations~(\ref{eq:S_noether}) and~(\ref{eq:S_orders}) mean that the Hamiltonian $H_0+H_1+H_2$ conserves $L_\perp$ through the fifth order in the slope. The remaining term $\delta_3H_2$ is of the seventh order and is compensated by the next term of the expansion.

\textit{Bare vertices.}---We substitute $w=\sum_kw_ke^{ikz}$. Each factor $w(z+x)-w(z)$ gives $e^{ikx}-1=2ie^{ikx/2}\sin(kx/2)$ for the corresponding wave. Because of the conservation of $\sum k$, the phase factors cancel in the product over all waves of a vertex, so that $\alpha^4$ and $\alpha^6$ give $\rho^{-4}\prod_js_j$ and $\rho^{-6}\prod_js_j$ with $\rho=\sqrt{x^2+a^2}$ and $s_j=2\sin(k_jx/2)$. In the terms with $\eta$, one incoming wave $i$ and one outgoing wave $r$ enter through $w'$. The remaining phase factor gives $k_ik_r\cos[(k_i+k_r)x/2]\prod_{j\ne i,r}s_j$, which is averaged over the four (for $A$) or nine (for $B$) choices of $i$ and $r$. Together with the common factor $1/\rho$, the factors $4$ and $36$ from Eq.~(\ref{eq:S_modes}) and the factor $2$ for the two signs of $z_2-z_1$, this gives the integrals in Eqs.~\mainVertices\ of the main text. The quadratic terms give the dispersion
\begin{equation}
\omega_k=2\left[k^2K_0(ka)-\frac{1-ka\,K_1(ka)}{a^2}\right]=k^2\left[\ln\frac{2}{ka}-\gamma-\frac12+\mathcal{O}\!\left((ka)^2\ln\frac1{ka}\right)\right],
\end{equation}
where $K_0$ and $K_1$ are the modified Bessel functions.

To compare with the original SHM, we replace $\rho$ by $x$ with the lower limit $a/2$, which is compensated by the local terms~(\ref{eq:S_shifts}). Expanding the products of sines into cosines, we then recover the integrals $D$, $E$, $P$, and $Q$ of Refs.~\cite{KozikSvistunov2004,KozikSvistunov2009} with $a_*=a/2$,
\begin{equation}
A\to6D-E,\qquad
B\to9\,(3P-5Q)-\frac32P_6,
\end{equation}
where $P$ is symmetrized over the incoming and over the outgoing waves. Reference~\cite{KozikSvistunov2009} denotes its vertices by the same letters, but with a different normalization. We write them as $A_{\mathrm{KS}}=(6D-E)/8\pi$ and $B_{\mathrm{KS}}=(3P-5Q)/4\pi$. Reference~\cite{KozikSvistunov2009} sets $\kappa=1$ in them and integrates up to the system size, which we take to infinity. The terms with $D$, $E$, $P$, and $Q$ are therefore the vertices of the original SHM, $A^{\orig}=8\pi A_{\mathrm{KS}}$ and $B^{\orig}=36\pi B_{\mathrm{KS}}$. The last term in $B$ is the contribution of $\Delta H$, which is absent there, so that $B=B^{\orig}-\frac32P_6$, whereas $A=A^{\orig}$. The numerical factors follow from the definition of $A_{\mathrm{KS}}$ and $B_{\mathrm{KS}}$ as the coefficients in $H_1/(8\pi)=\sum A_{\mathrm{KS}}\,a_1a_2a_3^*a_4^*$ and $H_2/(8\pi)=\sum B_{\mathrm{KS}}\,a_1a_2a_3a_4^*a_5^*a_6^*$, where $a_k=w_k/\sqrt{2}$ and the local terms are omitted.

\section{Numerical checks}
\label{sec:numerics}

We have verified Eqs.~(\ref{eq:S_result})--(\ref{eq:S_LLNR}) and~(\ref{eq:S_soft}) numerically at finite $a$, without expanding in $1/\Lambda$ and without using $\Delta H$. Expanding the Hamiltonian in $w$ expresses all amplitudes through the integrals
\begin{equation}
I_\nu(k)=\int d\zeta\,\frac{e^{ik\zeta}}{(\zeta^2+a^2)^{\nu+1/2}}\quad\text{(soft core)},\qquad
I_\nu(k)=\int_{|\zeta|>a}d\zeta\,\frac{e^{ik\zeta}}{|\zeta|^{2\nu+1}}\quad\text{(axial cutoff)}.
\end{equation}
The dispersion is $\omega_k=k^2I_0(k)-I_1(0)+I_1(k)$. For $n=2$ and $3$, let $\mathcal K$ be the list of the $n$ incoming wave numbers $k_i$ and the $n$ outgoing wave numbers taken with the opposite sign, $-k_r$. The amplitudes $A$ ($n=2$) and $B$ ($n=3$) are then given by
\begin{equation}
(n!)^2\Bigl\{g_n\,\Delta_{\mathcal K}I_n(0)
+\frac{g_{n-1}}{2n^2}\sum_{i,r}k_i k_r
\bigl[\Delta_{\mathcal K_{ir}}I_{n-1}(k_i)
+\Delta_{\mathcal K_{ir}}I_{n-1}(-k_r)\bigr]\Bigr\},
\label{eq:S_bare}
\end{equation}
where $g_n$ is the coefficient of $x^n$ in the expansion of $(1+x)^{-1/2}$, $\mathcal K_{ir}$ is the list $\mathcal K$ without $k_i$ and $-k_r$, and $\Delta_{\mathcal L}F(k)=\sum_{\mathcal S\subseteq\mathcal L}(-1)^{|\mathcal L|-|\mathcal S|}F\bigl(k+\sum_{k'\in\mathcal S}k'\bigr)$ is a repeated finite difference. For the soft core, this form is identical to Eqs.~\mainVertices\ of the main text, which we have verified numerically at finite $a$. We have also checked the relation to the original SHM: at $a=10^{-4}$, the difference between the soft core and the axial cutoff $a/2$ is $1.0000$ for $\omega_k/k^2$ at $k=1$ and $-1.5000$ for $B/P_6$, while $A$ differs by $2\times10^{-9}$ for wave numbers of order one, as expected from Eq.~(\ref{eq:S_shifts}).

Table~\ref{tab:check} shows the normalized effective amplitude
\begin{equation}
v=\frac{\Weff}{P_6} ,
\end{equation}
computed with high-precision arithmetic. The incoming triple and one outgoing wave number are fixed, and the other two outgoing wave numbers are found from the exact resonance conditions for each regularization and each $a$. Equation~(\ref{eq:S_LLNR}) corresponds to $v=-3$. With one long wave, $v$ is of order $q$ for the soft core at every core size. For the axial cutoff, it approaches $-3$ with corrections of order $1/\Lambda$, as expected.

\begin{table}[h]
\caption{Normalized effective amplitude $v$ for the soft core and for the axial cutoff at $q=10^{-4}$, for the collisions $k_1,k_2,q\to k_4,k_5,k_6$ (one long wave), $q_1,q_2,k_3\to k_4,k_5,k_6$ (two), and $q_1,q_2,k_3\to q_4,q_5,k_6$ (four). The unit of length is set by the wave numbers of the short waves, which are of order one. The logarithm is $\Lambda=\ln(2/a)$.}
\label{tab:check}
\begin{ruledtabular}
\begin{tabular}{lcccc}
Long waves & $a$ & $\Lambda$ & $v$, soft core & $v$, axial cutoff\\
\hline
One: $k_1=1$, $k_2=-1$, $k_4=0.3$
 & $10^{-4}$ & $9.9$ & $-2.51\times10^{-5}$ & $-4.005$\\
 & $10^{-8}$ & $19.1$ & $-2.62\times10^{-5}$ & $-3.413$\\
 & $10^{-16}$ & $37.5$ & $-2.66\times10^{-5}$ & $-3.189$\\
 & $10^{-32}$ & $74.4$ & $-2.69\times10^{-5}$ & $-3.091$\\
Two: $q_1=q$, $q_2=-2q$, $k_3=1$, $k_4=0.8$
 & $10^{-8}$ & $19.1$ & $-1.72\times10^{-6}$ & $-3.192$\\
 & $10^{-16}$ & $37.5$ & $-1.76\times10^{-6}$ & $-3.087$\\
 & $10^{-32}$ & $74.4$ & $-1.77\times10^{-6}$ & $-3.042$\\
Four: $q_1=q$, $q_2=2q$, $k_3=1$, $q_4=q/2$
 & $10^{-8}$ & $19.1$ & $0.204$ & $-2.725$\\
 & $10^{-16}$ & $37.5$ & $0.242$ & $-2.693$\\
 & $10^{-32}$ & $74.4$ & $0.266$ & $-2.693$\\
\end{tabular}
\end{ruledtabular}
\end{table}

\textit{Several long waves.}---The argument of Sec.~\ref{sec:symmetry} concerns one long wave. For two long waves on the same side, $q_1,q_2,k_3\to k_4,k_5,k_6$, the example in Table~\ref{tab:check} shows the same behavior. For four long waves of comparable length, $q_1,q_2,k_3\to q_4,q_5,k_6$, $v$ need not vanish even for the rotationally invariant Hamiltonian. In the example in the table, it extrapolates to $v\approx0.29$ as $a\to0$, in agreement with the value $0.2947$ obtained in Sec.~\ref{sec:direct}. The difference between the two regularizations again approaches $3$, in agreement with Eq.~(\ref{eq:S_result}), so that the axial cutoff gives $v\approx-2.7$. This does not affect the origin of the linear term in the case of one long wave.

\textit{Rotationally invariant Hamiltonian.}---We have tested Eq.~\mainHinv\ of the main text in two more ways.
\begin{enumerate}
\item \textit{Energy.} For the periodic curve $w=\epsilon(\cos z+0.4i\sin2z)$ at $a=10^{-2}$, the difference between $H_a$ and its expansion decreases as $\epsilon^{7.99}$ at small $\epsilon$, as expected for an error of the eighth order. Only pairs with $|z_1-z_2|<3$ are included in both.
\item \textit{Symmetry.} For the packet~(\ref{eq:S_packet}), we have computed all terms in Eq.~(\ref{eq:S_orders}) at $a=1$, $0.1$, $10^{-2}$, and $10^{-3}$. For example, at $a=0.1$ the two contributions to the first relation (from $H_1$ and $H_0$) are $\mp0.007560$, and those to the second one (from $H_2$ and $H_1$) are $\mp0.020823$. At all four values of $a$, the sums vanish within the numerical accuracy of about $10^{-8}$.
\end{enumerate}

\textit{Conservation of $L_\perp$.}---We have also tested the results of Sec.~\ref{sec:Lperp} on the full nonlocal Hamiltonian. We take the localized packet
\begin{equation}
w(z)=\frac{1}{30}\,\frac{d^4}{dz^4}\left[e^{-z^2/8}\left(e^{iz}+\tfrac14e^{2iz}\right)\right],
\label{eq:S_packet}
\end{equation}
whose maximum slope is $0.60$, compute $\dot{w}$ from the exact functional derivative of the Hamiltonian, and use it to evaluate $\dot L_\perp$. Table~\ref{tab:Lperp} shows that $\dot L_\perp$ for the axial cutoff agrees with Eq.~(\ref{eq:S_exact}) at each $a$ and approaches the limit~(\ref{eq:S_torque}). For the soft core, it vanishes within the numerical accuracy, which is set by the finite length of the computational domain: doubling this length reduces the residual by a factor of four. Adding $\Delta H$ to the axial-cutoff energy restores the conservation of $L_\perp$ as $a\to0$, within the same accuracy. The remaining violation decreases as $a^2$, and the next counterterm~(\ref{eq:S_DH2}) cancels it: evaluated from Eq.~(\ref{eq:S_exact}) at $a=0.1$, the violation is $9.6\times10^{-4}$ with $\Delta H$ alone and $4\times10^{-6}$ with both terms, and the latter decreases as $a^4$. We have also verified Eqs.~(\ref{eq:S_series}) and~(\ref{eq:S_DH2}) by computing the energy difference directly for a periodic curve. The same calculation confirms the coefficient of the logarithm in Eq.~(\ref{eq:S_soft_arc}).

\begin{table}[h]
\caption{Rate of change $\dot L_\perp$ for the packet~(\ref{eq:S_packet}), computed from the nonlocal equation of motion for the soft core and for the axial cutoff, from Eq.~(\ref{eq:S_exact}), and for the axial cutoff with the local correction $\Delta H$ added to the energy. The limit~(\ref{eq:S_torque}) is $-0.02402$.}
\label{tab:Lperp}
\begin{ruledtabular}
\begin{tabular}{ccccc}
$a$ & Soft core & Axial cutoff & Eq.~(\ref{eq:S_exact}) & Axial cutoff with $\Delta H$\\
\hline
$10^{-1}$ & $1.6\times10^{-5}$ & $-0.02304$ & $-0.02306$ & $9.8\times10^{-4}$\\
$10^{-2}$ & $1.6\times10^{-5}$ & $-0.02400$ & $-0.02401$ & $2.6\times10^{-5}$\\
$10^{-4}$ & $1.7\times10^{-5}$ & $-0.02401$ & $-0.02402$ & $1.7\times10^{-5}$
\end{tabular}
\end{ruledtabular}
\end{table}

We have also followed the evolution of the packet up to $t=0.3$ at $a=0.02$. For the axial cutoff, $L_\perp$ changes by $-0.00709-0.00091i$, in agreement with $-0.00710-0.00092i$ from the time integral of Eq.~(\ref{eq:S_exact}). This change is as large as the initial value, $|L_\perp|=0.00709$. For the soft core, the change is about $8\times10^{-6}$, a thousand times smaller.

\bibliography{refs}